\documentclass[lettersize,journal]{IEEEtran}
\usepackage{amsmath,amsfonts,amssymb}
\usepackage{algorithmic}
\usepackage{algorithm}
\usepackage{tabularx}
\usepackage{array}
\usepackage[caption=false,font=footnotesize]{subfig}
\usepackage{textcomp}
\usepackage{stfloats}
\usepackage{url}
\usepackage{verbatim}
\usepackage{graphicx}
\usepackage{cite}
\usepackage{multirow}
\usepackage{booktabs}
\usepackage{tikz}
\usepackage[table]{xcolor}
\usetikzlibrary{positioning, arrows.meta, fit, calc, backgrounds, shapes.geometric}

\usepackage{hyperref}
\hypersetup{hidelinks}

\newcommand{\lightline}{%
    \arrayrulecolor{gray!40}%
    \midrule[0.2pt]%
    \arrayrulecolor{black}%
}

\newcommand\submittedtext{%
    \normalfont\footnotesize This work has been submitted to the IEEE for possible publication. Copyright may be transferred without notice, after which this version may no longer be accessible.%
}

\newcommand\submittednotice{%
\begin{tikzpicture}[remember picture,overlay]
\node[anchor=south,yshift=14pt] at (current page.south) {\parbox{\textwidth}{\centering\submittedtext}};
\end{tikzpicture}%
}

\begin{document}

\title{Machine Learning Based Broadband Path Loss Modeling for Terahertz Band Aerial Networks}
\author{
Iman~Alizadeh~Fakouri,
Rojin~Salmani\textsuperscript{\ensuremath{\dagger}},
Amitis~Mirabedini\textsuperscript{\ensuremath{\dagger}},
Sina~Jorjani,~\IEEEmembership{Student Member,~IEEE}, \\ 
Mikail~Erdem,~\IEEEmembership{Member,~IEEE},
Caglar~Tunc,~\IEEEmembership{Member,~IEEE},
and Ozgur~Gurbuz,~\IEEEmembership{Senior Member,~IEEE}
\thanks{\textsuperscript{\ensuremath{\dagger}}Rojin~Salmani and Amitis~Mirabedini contributed equally to this work.}
\thanks{This work was supported in part by the Scientific and Technological Research Council of Turkiye (TUBITAK) under Grant No. 224N014, in part by Horizon Europe under MSCA-2024-PF-01 Project
No. 101207731, and in part by the Hamad Bin Khalifa University (HBKU) Research Matching Fund Program (RMFP), 1st Cycle (HBKU-INT-VPR-RMFP-01-8).} 
\thanks{The source code will be available at \url{https://github.com/rojinsalmani/THz-Path-Loss-Modeling}.}
\thanks{Iman~Alizadeh~Fakouri, Rojin~Salmani, and 
Amitis~Mirabedini are with the Department of Electrical Engineering, Sharif University of Technology, Tehran, Iran (e-mail: \href{mailto:imanfakury1382@gmail.com}{imanfakury1382@gmail.com}; \href{mailto:rojinsalmani5@gmail.com}{rojinsalmani5@gmail.com}; \href{mailto:mirabediniamitis@gmail.com}{mirabediniamitis@gmail.com}).}
\thanks{Sina~Jorjani, Ozgur~Gurbuz, and Caglar~Tunc are with the Faculty
of Engineering and Natural Sciences, Sabanci University, Istanbul, 34956,
Turkiye (e-mail: \href{mailto:sina.jorjani@sabanciuniv.edu}{sina.jorjani@sabanciuniv.edu}; \href{mailto:ogurbuz@sabanciuniv.edu}{ogurbuz@sabanciuniv.edu}; \href{mailto:caglar.tunc@sabanciuniv.edu}{caglar.tunc@sabanciuniv.edu}).}%
\thanks{Mikail~Erdem is with the College of Science and Engineering, Hamad Bin Khalifa University, Doha, 34110, Qatar (e-mail: \href{mailto:merdem@hbku.edu.qa}{merdem@hbku.edu.qa}).}
}

\maketitle
\begin{abstract}
Accurate path loss modeling is important for link-budget analysis and routing in terahertz (THz) aerial networks, but radiative transfer tools are computationally expensive for repeated network simulations. To address this issue, this paper proposes three models for broadband THz path loss prediction---a four-dimensional (4D) cascaded regression model, a physics-anchored residual network (PARN), and a physics-anchored mixture-of-experts (PA-MoE) architecture---and evaluates them against existing regression benchmarks across four atmospheric profiles and three aerial communication scenarios over the 0.1--1.0~THz frequency range. The results show that the 4D regression model matches the accuracy of more complex regression benchmarks in smooth transmission bands while requiring fewer parameters. However, it cannot accurately capture sharp molecular absorption peaks across the spectrum and requires a separate model for each atmospheric profile, communication scenario, and frequency sub-band. PARN addresses these limitations through a single neural network, while PA-MoE further combines expert networks and regional gating to account for the distinct spectral behaviors of low-absorption bands and peak regions. Compared with the regression models, both neural models reduce the normalized root mean square error (NRMSE) by one to over two orders of magnitude across the full spectrum, with PA-MoE achieving the highest accuracy under all conditions. Finally, a comparison of parameter count, computational cost, and measured inference latency highlights the accuracy--complexity trade-offs among the evaluated models.
\end{abstract}

\begin{IEEEkeywords}
Aerial networks, atmospheric absorption, machine learning, non-terrestrial networks, path loss, terahertz communications.\submittednotice
\end{IEEEkeywords}
\section{Introduction}
\label{sec:introduction}

\IEEEPARstart{T}{he} demand for higher data rates has pushed wireless
communications toward higher-frequency bands with larger available
bandwidths. However, terahertz (THz) propagation
is strongly affected by severe free-space path loss (FSPL) and frequency-dependent atmospheric absorption mainly due to molecular resonances associated with water vapor
and oxygen~\cite{taleb2023}. In this context, THz communications at higher altitudes are favorable, as the concentrations of oxygen and water vapor generally decrease with altitude, which reduces atmospheric absorption, while line-of-sight (LoS) links can be more easily maintained~\cite{saeed2020altitudes, saeed2021variable}. As a result, the THz band ($0.1$--$10$~THz) is considered to be a promising enabler for next-generation 6G non-terrestrial networks (NTNs)~\cite{azari2022ntn}.

Despite the potential of THz communications for NTNs, operating in the THz band in such networks comes with its own set of challenges. Notably, in mobile aerial scenarios where the transceivers' locations and the propagation geometry are highly dynamic, not only accurate but also computationally efficient path loss prediction becomes crucial for link-budget analysis, routing decisions, and exploiting the merits of THz broadband communications~\cite{serghiou2022thz,lou2026routing}.
However, many existing studies on THz propagation, including
those considering NTN scenarios, rely on empirical measurements
or physics-based propagation tools to characterize THz path
loss~\cite{saeed2021variable,yang2024universal,khan2026ntn,kokkoniemi2021los}.
The former are typically limited to specific frequency ranges,
propagation scenarios, and atmospheric conditions~\cite{taleb2023,serghiou2022thz}, while the latter,
especially those relying on line-by-line absorption
calculations, can be computationally expensive when repeatedly
evaluated under varying propagation conditions~\cite{kokkoniemi2021los,yan2026efficient}.

In this work, we focus on the aerial segment of NTNs and address these limitations through compact regression and neural-network-based approaches for accurate and computationally efficient path loss prediction. Specifically, we consider three aerial communication scenarios for low-altitude drones, medium-altitude unmanned aerial vehicles (UAVs), and high-altitude platform stations (HAPSs), namely drone-to-drone (Dr2Dr), UAV-to-UAV (U2U), and HAPS-to-HAPS (H2H) links, under four atmospheric profiles: U.S. Standard Atmosphere 1976 (hereafter U.S. Standard)~\cite{nasa1976}, Tropical, Arctic Winter, and Midlatitude Summer.

\subsection{Related Work}
The need for accurate path loss characterization in the THz band has led to a rich body of research in the literature. The existing studies can be broadly classified into three categories: \textit{(i)} experimental measurements and physics-based propagation tools, \textit{(ii)} analytical and classical machine learning (ML)-based models, and \textit{(iii)} neural-network-based models. However, these categories are not mutually exclusive, as some studies combine detailed propagation calculations with analytical, classical ML, or neural-network-based approaches.

The first category relies on measurement campaigns and detailed physics-based propagation tools to characterize THz path loss under different atmospheric and propagation conditions. In this regard, tools such as the atmospheric model
(\texttt{am})~\cite{paine2024am}, the line-by-line radiative
transfer model (LBLRTM)~\cite{clough2005}, the International
Telecommunication Union Radiocommunication Sector (ITU-R)
P.676 model~\cite{itu676}, and the high-resolution transmission molecular absorption database (HITRAN) on the Web (HotW) tool~\cite{hitranweb}
are used to evaluate frequency-dependent molecular absorption
under various atmospheric conditions. A comparative evaluation
of these four tools for THz aerial communications is provided
in~\cite{sekeroglu2025tools}.
Furthermore, the sensitivity of THz propagation to temperature and humidity is characterized through measurements in~\cite{taleb2023}. 

For aerial and space-air-ground links, more comprehensive studies have investigated THz attenuation by considering several propagation impairments beyond molecular absorption.
In \cite{yang2024universal}, a physics-based attenuation model
is developed to account for molecular absorption, scattering,
and other attenuation effects across different atmospheric
layers. It is shown that the contribution of these effects to
the total path loss varies with altitude and atmospheric
conditions, with losses beyond FSPL becoming negligible above
50~km under the considered assumptions. For satellite-to-ground links, \cite{zhang2026satground}
investigates THz channel characteristics under different
transmission architectures, incorporating FSPL and atmospheric absorption using ITU-R P.676 and year-long regional meteorological data.
More recently, \cite{khan2026ntn} investigates various
atmospheric loss mechanisms in different NTN scenarios across
geographical locations, climates, and seasons, highlighting
the impact of atmospheric conditions and link geometry,
particularly for links passing through the lower atmospheric
layers. In \cite{cantosroman2026global}, a global-scale comparison of THz (0.22~THz) and free-space optical (FSO, 1550~nm) propagation over vertical atmospheric paths is presented, considering molecular absorption, hydrometeor-induced attenuation, and atmospheric turbulence.
However, experimental measurements are limited to the conditions under which they are performed, while repeated evaluations of detailed physics-based propagation models can be computationally demanding. This can become particularly costly in network planning and optimization, where frequent path loss predictions are required for adaptive control.

To reduce the complexity of path loss evaluation, analytical and classical ML-based approaches are developed to approximate THz propagation loss.
Analytical formulations accounting for molecular line absorption and water-vapor continuum absorption are proposed for the 100--600~GHz band in \cite{danobrega2023channel},
while cascaded regression of atmospheric transmittance is used to obtain compact altitude-, distance-, and frequency-dependent expressions for THz drone communications in \cite{erdem2023simple}.
More recently, in \cite{jorjani2026}, regression-based path loss modeling is extended to aerial links with arbitrary three-dimensional (3D) geometry, where the zenith angle $\theta$ is considered
through $\theta$-adaptive and $\theta$-agnostic approaches.
Other classical ML methods, such as random forests,
gradient boosting, and multivariate polynomial regression,
have also been investigated for indoor sub-THz and THz
path loss prediction. In~\cite{liao2024subthz}, random-forest
models are trained on indoor measurements at 140, 220,
and 280~GHz alongside environmental features, while all
three methods are evaluated for indoor THz path loss
prediction using data generated by the COST-231 multi-wall model in~\cite{elburki2024indoor}.
These studies show that analytical and classical ML-based models can provide accurate path loss estimates with relatively low evaluation complexity. Nevertheless, their performance and applicability depend on the selected model structures and the ranges of frequencies, atmospheric conditions, and link geometries considered during fitting. As a result, these approaches may struggle to maintain accuracy across multiple atmospheric profiles and a wide frequency range, limiting their generalizability to different propagation scenarios of interest.

Neural-network-based methods have been investigated to capture complex and nonlinear relations between path loss and propagation parameters using measured or simulated data.
For indoor THz communications, neural networks are evaluated
for path loss prediction in~\cite{elburki2024indoor}.
In the case of aerial communications, neural-network-based approaches are developed using ray-tracing data, measurements, and geometrical features~\cite{li2022a2g,hussain2024geometry}; however, these studies consider lower frequencies (2--39~GHz), where the dominant propagation effects differ from those of the THz band. More recently, neural networks have also been explored for THz satellite communications, including transformer-based symbolic regression to recover the FSPL expression for inter-satellite links~\cite{he2024symbolic} and a physics-informed neural network model to dynamically compensate for atmospheric attenuation in THz satellite links~\cite{konduri2026atmospheric}. Nevertheless, to the best of our knowledge, neural-network-based broadband THz path loss prediction across multiple atmospheric profiles and aerial communication scenarios remains unexplored. Table~\ref{tab:thz_related_work} summarizes the most relevant studies discussed above.

\begin{table*}[t]
\caption{Summary of THz Band Path Loss Modeling Studies}
\label{tab:thz_related_work}
\centering
\scriptsize
\setlength{\tabcolsep}{2.5pt}
\renewcommand{\arraystretch}{1.10}
\setlength{\aboverulesep}{0pt}
\setlength{\belowrulesep}{0pt}
\begin{tabularx}{\textwidth}{@{}
    >{\raggedright\arraybackslash}p{0.065\textwidth}
    >{\centering\arraybackslash}p{0.075\textwidth}
    >{\raggedright\arraybackslash}p{0.270\textwidth}
    >{\raggedright\arraybackslash}p{0.105\textwidth}
    >{\raggedright\arraybackslash}X@{}}
\hline
\textbf{Reference} &
\textbf{Category} &
\textbf{Propagation scenario} &
\textbf{Frequency (THz)} &
\textbf{Modeling approach} \\
\hline

\cite{erdem2023simple}
& (ii)
& Horizontal, low-altitude drone links
& 0.79--0.94 (OBs)
& Compact cascaded regression fitted to LBLRTM transmittance,
parameterized by altitude, distance, and frequency \\
\lightline
\cite{danobrega2023channel}
& (ii)
& General atmospheric links
& 0.1--0.6
& Analytical channel-loss model accounting for molecular-line
and water-vapor continuum absorption \\
\lightline
\cite{taleb2023}
& (i)
& Atmospheric paths under varied temperature \newline and humidity
& 0.2--1
& Experimental characterization of atmospheric attenuation
and refractivity under varying temperature and humidity
conditions \\
\lightline
\cite{yang2024universal}
& (i)
& Space--air--ground links through different atmospheric layers
& 0.1--1
& Physics-based attenuation model incorporating the effects
of molecules, condensed particles, and free electrons \\
\lightline
\cite{liao2024subthz}
& (i), (ii)
& Indoor hallway, lobby, and laboratory
& 0.14, 0.22, 0.28
& Measured path loss, empirical modeling, and random-forest
prediction using environmental features \\
\lightline
\cite{elburki2024indoor}
& (ii), (iii)
& Indoor links with walls and obstructions
& 1--10, 30, 100
& Polynomial regression, random forests, gradient boosting,
and neural networks trained on COST-231-based simulated data \\
\lightline
\cite{sekeroglu2025tools}
& (i), (ii)
& Horizontal and vertical drone links; U.S. Standard
and Tropical profiles
& 0.79--0.94 (OBs)
& Comparison of \texttt{am}, LBLRTM, ITU-R, and HotW,
with regression fitting to the first three tools within OBs \\
\lightline
\cite{zhang2026satground}
& (i)
& Satellite-to-ground links with different
transmission architectures
& 0.03--1
& Physics-based channel modeling incorporating FSPL
and ITU-R P.676-based atmospheric absorption using
regional meteorological data \\
\lightline
\cite{konduri2026atmospheric}
& (iii)
& THz satellite links under varying atmospheric conditions
& 0.1--10
& Physics-informed deep learning for adaptive compensation
of atmospheric attenuation and dispersion \\
\lightline
\cite{khan2026ntn}
& (i)
& Ground-to-airborne, ground-to-satellite, and
satellite-to-airborne links under varied weather
& 0.01--1
& Physics-based evaluation of gaseous absorption,
rain, cloud, snow, and scintillation losses
within their applicable frequency ranges \\
\lightline
\cite{jorjani2026}
& (ii)
& Dr2Dr, U2U, and H2H; arbitrary 3D link geometries
& 0.1--1~(OBs)
& $\theta$-adaptive and $\theta$-agnostic regression models
for aerial THz path loss prediction \\
\lightline
\cite{cantosroman2026global}
& (i)
& Vertical atmospheric links across diverse climates and regions
& 0.22
& Global comparison of THz and FSO (1550~nm) atmospheric attenuation,
considering molecular absorption, hydrometeors, and
atmospheric turbulence \\

\hline
\textbf{This study}
& (ii), (iii)
& Dr2Dr, U2U, and H2H; multiple atmospheric profiles
and arbitrary 3D link geometries
& 0.1--1
& Compact 4D cascaded regression, Physics-Anchored Residual
Network (PARN), and Physics-Anchored Mixture-of-Experts
(PA-MoE) models \\
\hline
\end{tabularx}

\vspace{2pt}
\begin{minipage}{\textwidth}
\scriptsize
\emph{Categories:}
(i) experimental measurements and physics-based propagation tools;
(ii) analytical and classical ML-based models;
(iii) neural-network-based models

\emph{Abbreviations:}
Dr2Dr: drone-to-drone;
U2U: UAV-to-UAV;
H2H: HAPS-to-HAPS;
FSPL: free-space path loss;
FSO: free-space optical

\emph{Frequency coverage:}
Operational bands (OBs) denote low-absorption intervals
within the specified frequency range.
\end{minipage}
\end{table*}
\subsection{Contributions}
Despite advances in THz propagation modeling, achieving accurate and computationally efficient path loss prediction under diverse atmospheric conditions and aerial scenarios over a broad frequency range is still challenging. To address this, we propose and evaluate three ML-based path loss modeling approaches---one compact regression-based model and two neural-network-based architectures---whose contributions can be listed as follows:
\begin{itemize}
    \item A four-dimensional (4D) cascaded regression model is proposed to reduce the number of fitted parameters compared with existing regression models while maintaining low computational complexity and prediction accuracy within low-absorption frequency sub-bands.

    \item A Physics-Anchored Residual Network (PARN) is proposed for broadband absorption loss prediction across all considered atmospheric profiles, aerial scenarios, and frequencies within a single model. Combining trainable Fourier feature embeddings with residual blocks, PARN captures rapid frequency-dependent variations without separate per-condition parameter sets. In addition to modeling operational bands, it performs well in absorption peak regions, which is useful for sensing applications~\cite{abina2023analytical}.

    \item A Physics-Anchored Mixture-of-Experts (PA-MoE) architecture is proposed, extending the pre-trained PARN backbone with specialized residual and high-absorption experts combined via learned regional gating networks to capture the distinct spectral behaviors of smooth operational bands and absorption peak regions.

    \item Accuracy evaluations show that PARN and PA-MoE outperform regression baselines even when fitted per profile, scenario, and sub-band, particularly near absorption peaks: PARN reduces the normalized root mean square error (NRMSE) by over an order of magnitude in U2U operational bands and by one to over two orders of magnitude across the full spectrum, while PA-MoE achieves the lowest error under all conditions, lowering Dr2Dr and U2U NRMSE by over an order of magnitude within operational bands and by more than two orders of magnitude across the full spectrum.

    Furthermore, complexity and latency analysis shows that the 4D model uses the fewest parameters and achieves the fastest inference, whereas PARN and PA-MoE trade higher computational complexity for improved modeling accuracy.
\end{itemize}
The rest of this paper is organized as follows. Section~\ref{subsec:system_model} presents the system model and formulates the THz path loss problem for aerial communication links. Section~\ref{sec:methods} explains the proposed modeling methods: the 4D cascaded regression model, PARN, and PA-MoE. Section~\ref{sec:results} describes the multi-profile THz dataset generation framework and presents the numerical evaluation of the proposed models across atmospheric profiles, aerial communication scenarios, and broadband frequencies. Section~\ref{sec:complexity} analyzes the computational complexity and latency of the proposed methods. Finally, Section~\ref{sec:conclusion} concludes the paper.

\section{System Model}
\label{subsec:system_model}

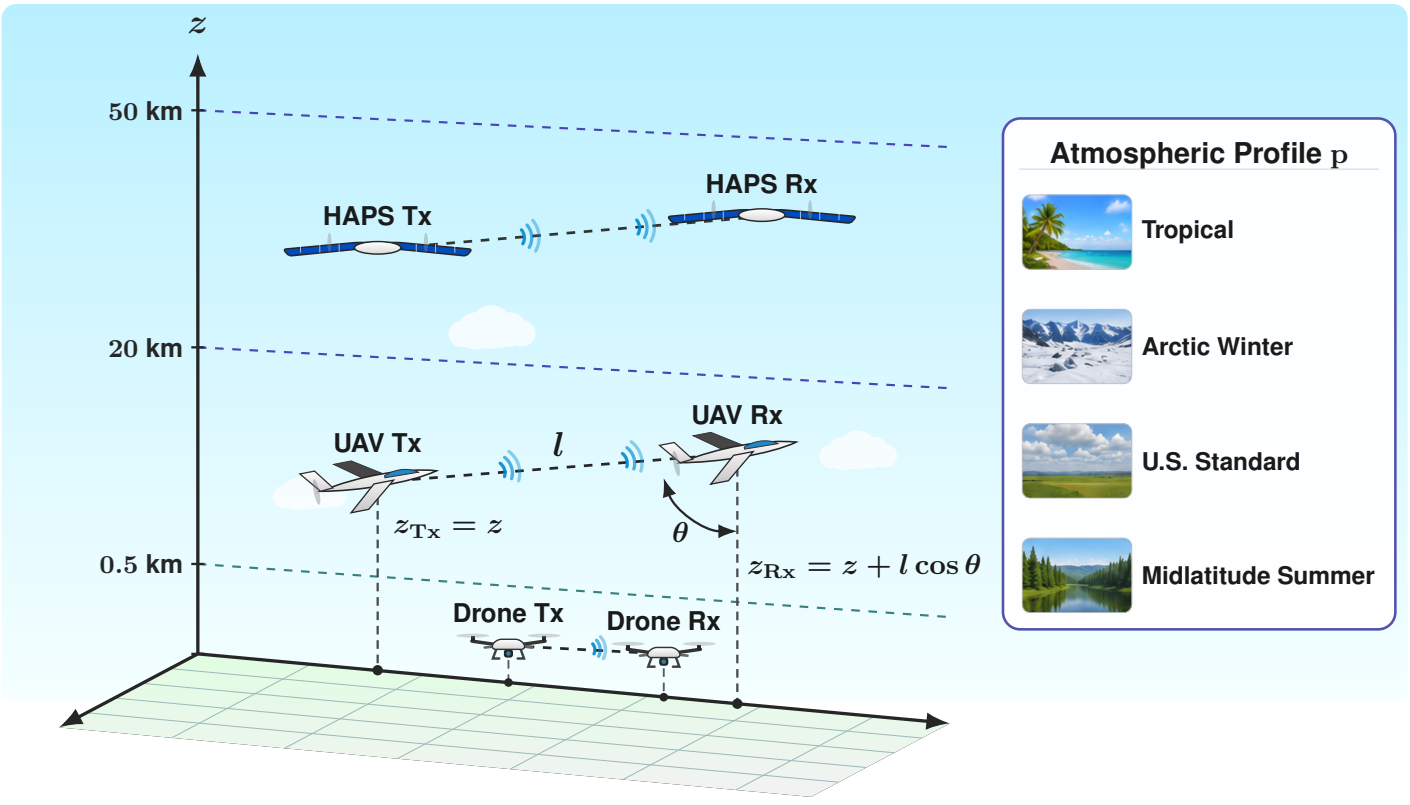
\begin{figure}[!t]
\centering
\makebox[\columnwidth][c]{\resizebox{1.05\columnwidth}{!}{%
\begin{tikzpicture}[
    >=Latex,
    font=\sffamily\bfseries,
    pics/drone/.style={
        code={
            \draw[line width=1.2pt, black!80, line cap=round] (-0.40, 0.05) -- (-0.12, 0.01);
            \draw[line width=1.2pt, black!80, line cap=round] ( 0.40, 0.05) -- ( 0.12, 0.01);
            \draw[line width=0.9pt, black!60, line cap=round] (-0.26,-0.02) -- (-0.08, 0.00);
            \draw[line width=0.9pt, black!60, line cap=round] ( 0.26,-0.02) -- ( 0.08, 0.00);
            \draw[line width=0.85pt, black!75, line cap=round] (-0.13,-0.03) -- (-0.17,-0.14) -- (-0.10,-0.14);
            \draw[line width=0.85pt, black!75, line cap=round] ( 0.13,-0.03) -- ( 0.17,-0.14) -- ( 0.10,-0.14);
            \fill[black!85, rounded corners=1pt] (-0.05,-0.13) rectangle (0.05,-0.04);
            \fill[cyan!50!black] (0,-0.085) circle (0.025);
            \fill[top color=white, bottom color=gray!35, draw=black!80, line width=0.5pt, rounded corners=2pt]
                (-0.20, -0.04) -- (-0.14, 0.07) -- (0.14, 0.07) -- (0.20, -0.04) -- cycle;
            \fill[black!85] (-0.41, 0.05) rectangle (-0.37, 0.10);
            \fill[black!85] ( 0.37, 0.05) rectangle ( 0.41, 0.10);
            \fill[black!45, opacity=0.35] (-0.39, 0.11) ellipse (0.18 and 0.022);
            \fill[black!45, opacity=0.35] ( 0.39, 0.11) ellipse (0.18 and 0.022);
        }
    },
    pics/uav/.style={
        code={
            \fill[gray!55!black, draw=black!80, very thin] (-0.10, 0.04) -- (-0.40, 0.26) -- (-0.22, 0.26) -- (0.12, 0.04) -- cycle;
            \fill[top color=white, bottom color=gray!30, draw=black!85, line width=0.55pt]
                (-0.58, 0.02) .. controls (-0.18, 0.10) and (0.32, 0.09) .. (0.60, 0.00)
                .. controls (0.32,-0.07) and (-0.22,-0.05) .. (-0.58, 0.02) -- cycle;
            \fill[cyan!55!blue!80, draw=black!80, very thin] (0.08, 0.05) .. controls (0.22, 0.11) and (0.36, 0.07) .. (0.42, 0.02) -- (0.08, 0.03) -- cycle;
            \fill[top color=white, bottom color=gray!35, draw=black!80, line width=0.45pt]
                (-0.58, 0.02) -- (-0.75, 0.23) -- (-0.60, 0.23) -- (-0.45, 0.03) -- cycle;
            \fill[top color=gray!10, bottom color=gray!45, draw=black!85, line width=0.45pt]
                (-0.04,-0.01) -- (-0.32,-0.25) -- (-0.14,-0.25) -- (0.16,-0.01) -- cycle;
            \fill[black!50, opacity=0.4] (-0.62, 0.02) ellipse (0.028 and 0.13);
        }
    },
    pics/haps/.style={
        code={
            \fill[blue!60!cyan!75!black, draw=black!85, line width=0.55pt, rounded corners=1pt]
                (-0.98, 0.00) -- (-0.22, 0.07) -- (0.22, 0.07) -- (0.98, 0.00)
                -- (0.92,-0.07) -- (0.22, 0.00) -- (-0.22, 0.00) -- (-0.92,-0.07) -- cycle;
            \foreach \x in {-0.80, -0.60, -0.40, -0.18, 0.0, 0.18, 0.40, 0.60, 0.80} {
                \draw[white, very thin, opacity=0.65] (\x,-0.035) -- (\x, 0.055);
            }
            \fill[top color=white, bottom color=gray!30, draw=black!85, line width=0.5pt]
                (0, 0.015) ellipse (0.24 and 0.065);
            \fill[black!45, opacity=0.4] (-0.50, 0.07) ellipse (0.022 and 0.10);
            \fill[black!45, opacity=0.4] ( 0.50, 0.07) ellipse (0.022 and 0.10);
        }
    },
    pics/thzwave/.style={
        code={
            \foreach \r/\op in {0.15/0.90, 0.24/0.65, 0.33/0.40} {
                \draw[cyan!70!blue, line width=1.15pt, opacity=\op, line cap=round]
                    ({-35}:\r) arc ({-35}:{35}:\r);
            }
        }
    },
    pics/cloud/.style={
        code={
            \fill[white, opacity=0.75]
                (0,0) circle (0.24) (0.20,0.05) circle (0.28) (0.44,0.02) circle (0.22)
                (0.60,-0.03) circle (0.17) (-0.18,-0.04) circle (0.17) (0.20,-0.07) ellipse (0.46 and 0.15);
        }
    },
    node_lbl/.style={
        font=\sffamily\small\bfseries, text=black!90,
        inner sep=1pt
    },
    math_lbl/.style={
        font=\sffamily\normalsize\bfseries\boldmath, text=black!90,
        inner sep=1pt
    },
    ztick_lbl/.style={
        anchor=east, font=\sffamily\small\bfseries\boldmath, text=black!85,
        inner sep=1.5pt
    }
]

\begin{scope}
    \clip[rounded corners=5pt] (0,0) rectangle (17.2, 9.8);
    
    \shade[top color=blue!22!cyan!28, middle color=cyan!12!blue!10, bottom color=cyan!4!white]
        (0, 1.3) rectangle (17.2, 9.8);

    \pic[scale=0.95] at (5.8, 5.8) {cloud};
    \pic[scale=0.85] at (10.3, 4.3) {cloud};
    \pic[scale=0.80] at (3.6, 3.8) {cloud};

    \fill[top color=teal!12!green!12, bottom color=teal!4!gray!10]
        (2.4, 1.85) -- (11.6, 1.00) -- (9.9, 0.10) -- (0.7, 0.95) -- cycle;

    \foreach \t in {0.2, 0.4, 0.6, 0.8} {
        \draw[teal!40!gray!55, very thin]
            ($(2.4,1.85)!\t!(0.7,0.95)$) -- ($(11.6,1.00)!\t!(9.9,0.10)$);
    }
    \foreach \s in {0.15, 0.30, 0.45, 0.60, 0.75, 0.90} {
        \draw[teal!40!gray!55, very thin]
            ($(2.4,1.85)!\s!(11.6,1.00)$) -- ($(0.7,0.95)!\s!(9.9,0.10)$);
    }

    \draw[blue!45!gray, dashed, line width=0.75pt] (2.4, 8.50) -- (11.6, 8.05);
    \draw[blue!45!gray, dashed, line width=0.75pt] (2.4, 5.60) -- (11.6, 5.10);
    \draw[teal!55!gray, dashed, line width=0.75pt] (2.4, 2.95) -- (11.6, 2.30);
\end{scope}

\coordinate (O) at (2.4, 1.85);
\draw[->, >=Latex, line width=1.15pt, black!85] (O) -- (2.4, 9.20)
    node[above=3pt, font=\large\bfseries\boldmath] {$z$};
\draw[->, >=Latex, line width=1.15pt, black!85] (O) -- (11.6, 1.00);
\draw[->, >=Latex, line width=1.15pt, black!85] (O) -- (0.7, 0.95);

\draw[thick, black!85] (2.32, 8.50) -- (2.48, 8.50);
\node[ztick_lbl] at (2.28, 8.50) {$50\text{ km}$};

\draw[thick, black!85] (2.32, 5.60) -- (2.48, 5.60);
\node[ztick_lbl] at (2.28, 5.60) {$20\text{ km}$};

\draw[thick, black!85] (2.32, 2.95) -- (2.48, 2.95);
\node[ztick_lbl] at (2.28, 2.95) {$0.5\text{ km}$};

\draw[thick, black!85] (2.32, 1.85) -- (2.48, 1.85);

\coordinate (H1) at (4.60, 6.80);
\coordinate (H2) at (9.30, 7.20);

\draw[dashed, line width=0.95pt, black!80] (H1) -- (H2);
\pic[rotate=5.5] at ($(H1)!0.35!(H2)$) {thzwave};
\pic[rotate=5.5] at ($(H1)!0.65!(H2)$) {thzwave};

\pic[scale=1.18] at (H1) {haps};
\node[above=7pt, node_lbl] at (H1) {HAPS Tx};

\pic[scale=1.18] at (H2) {haps};
\node[above=7pt, node_lbl] at (H2) {HAPS Rx};

\coordinate (N1_g) at (4.60, 1.65);
\coordinate (N2_g) at (9.00, 1.24);

\coordinate (N1) at (4.60, 3.95);
\coordinate (N2) at (9.00, 4.30);

\draw[densely dashed, line width=0.8pt, black!70] (N1) -- (N1_g)
    node[pos=0.25, right=4pt, math_lbl] {$z_{\mathrm{Tx}} = z$};
\fill[black!85] (N1_g) circle (1.8pt);

\draw[densely dashed, line width=0.8pt, black!70] (N2) -- (N2_g)
    node[pos=0.45, right=2pt, math_lbl] {$z_{\mathrm{Rx}} = z + l\cos\theta$};
\fill[black!85] (N2_g) circle (1.8pt);

\draw[dashed, line width=0.95pt, black!85] (N1) -- (N2)
    node[pos=0.55, above left=3pt, math_lbl, font=\large\bfseries\boldmath] {$l$};

\draw[<->, >=Latex, line width=0.8pt, black!85]
    ($(N2)+(0,-0.95)$) arc (270:198.2:0.95);
\node[math_lbl, font=\normalsize\bfseries\boldmath] at ($(N2)+(234:1.18)$) {$\theta$};

\pic[rotate=18.2] at ($(N1)!0.32!(N2)$) {thzwave};
\pic[rotate=18.2] at ($(N1)!0.66!(N2)$) {thzwave};

\pic[scale=1.22, rotate=11] at (N1) {uav};
\node[above=9pt, node_lbl] at (N1) {UAV Tx};

\pic[scale=1.22, rotate=11] at (N2) {uav};
\node[above=9pt, node_lbl] at (N2) {UAV Rx};

\coordinate (D1_g) at (6.20, 1.50);
\coordinate (D2_g) at (8.10, 1.32);
\coordinate (D1)   at (6.20, 1.95);
\coordinate (D2)   at (8.10, 1.85);

\draw[densely dashed, line width=0.65pt, black!65] (D1) -- (D1_g);
\fill[black!85] (D1_g) circle (1.5pt);

\draw[densely dashed, line width=0.65pt, black!65] (D2) -- (D2_g);
\fill[black!85] (D2_g) circle (1.5pt);

\draw[dashed, line width=0.95pt, black!85] (D1) -- (D2);
\pic[scale=0.72, rotate=7.5] at ($(D1)!0.50!(D2)$) {thzwave};

\pic[scale=1.12] at (D1) {drone};
\node[above=7pt, node_lbl] at (D1) {Drone Tx};

\pic[scale=1.12] at (D2) {drone};
\node[above=7pt, node_lbl] at (D2) {Drone Rx};

\fill[white, fill opacity=0.96, draw=blue!35!gray, line width=0.9pt, rounded corners=6pt]
    (12.25, 2.15) rectangle (17.05, 8.40);

\node[anchor=north, font=\sffamily\normalsize\bfseries\boldmath, text=black!90]
    at (14.65, 8.24) {Atmospheric Profile $\mathbf{p}$};
\draw[black!15, thin] (12.45, 7.78) -- (16.85, 7.78);

\begin{scope}[shift={(12.48, 6.55)}]
    \clip[rounded corners=3pt] (0,0) rectangle (1.35, 0.92);
    \IfFileExists{tropical.pdf}{
        \node[inner sep=0pt, anchor=south west] at (0,0) {\includegraphics[width=1.35cm, height=0.92cm]{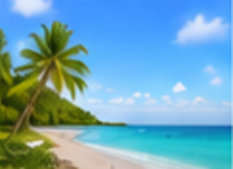}};
    }{
        \fill[cyan!45!blue!60] (0,0.3) rectangle (1.35, 0.92);
        \fill[cyan!75!teal] (0,0) rectangle (1.35, 0.35);
        \fill[yellow!45!orange!35] (0,0) -- (0.8,0) -- (0,0.3) -- cycle;
        \draw[brown!70!black, line width=1.4pt] (0.2, 0.12) .. controls (0.27, 0.41) .. (0.4, 0.68);
        \draw[green!60!black, line width=1.3pt, line cap=round] (0.4, 0.68) -- (0.12, 0.75);
        \draw[green!60!black, line width=1.3pt, line cap=round] (0.4, 0.68) -- (0.2, 0.54);
        \draw[green!60!black, line width=1.3pt, line cap=round] (0.4, 0.68) -- (0.65, 0.75);
        \draw[green!60!black, line width=1.3pt, line cap=round] (0.4, 0.68) -- (0.6, 0.54);
    }
    \draw[black!25, line width=0.6pt, rounded corners=3pt] (0,0) rectangle (1.35, 0.92);
\end{scope}
\node[anchor=west, align=left, font=\fontsize{8.5}{10}\selectfont\sffamily\bfseries, inner sep=0pt, text=black!90] at (13.94, 7.01)
    {Tropical};

\begin{scope}[shift={(12.48, 5.15)}]
    \clip[rounded corners=3pt] (0,0) rectangle (1.35, 0.92);
    \IfFileExists{arctic.pdf}{
        \node[inner sep=0pt, anchor=south west] at (0,0) {\includegraphics[width=1.35cm, height=0.92cm]{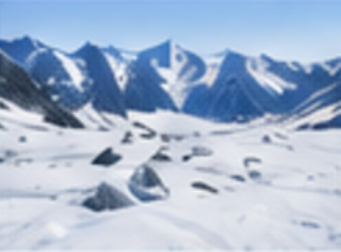}};
    }{
        \fill[blue!25!gray!35] (0,0) rectangle (1.35, 0.92);
        \fill[blue!40!gray!75] (0,0.25) -- (0.4,0.78) -- (0.8,0.25) -- cycle;
        \fill[white] (0.24,0.55) -- (0.4,0.78) -- (0.56,0.55) -- cycle;
        \fill[blue!50!gray!65] (0.52,0.25) -- (0.97,0.8) -- (1.35,0.25) -- cycle;
        \fill[white] (0.77,0.55) -- (0.97,0.8) -- (1.15,0.55) -- cycle;
        \fill[white!95!blue] (0,0) rectangle (1.35, 0.29);
    }
    \draw[black!25, line width=0.6pt, rounded corners=3pt] (0,0) rectangle (1.35, 0.92);
\end{scope}
\node[anchor=west, align=left, font=\fontsize{8.5}{10}\selectfont\sffamily\bfseries, inner sep=0pt, text=black!90] at (13.94, 5.61)
    {Arctic Winter};

\begin{scope}[shift={(12.48, 3.75)}]
    \clip[rounded corners=3pt] (0,0) rectangle (1.35, 0.92);
    \IfFileExists{us_std.pdf}{
        \node[inner sep=0pt, anchor=south west] at (0,0) {\includegraphics[width=1.35cm, height=0.92cm]{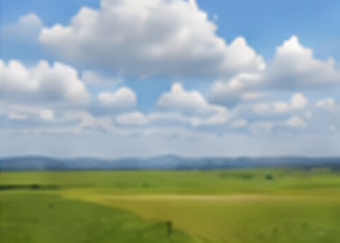}};
    }{
        \fill[cyan!45!blue!45] (0,0.34) rectangle (1.35, 0.92);
        \fill[white, opacity=0.9] (0.4,0.67) circle (0.12) (0.57,0.7) circle (0.16) (0.77,0.65) circle (0.11);
        \fill[green!55!olive!75] (0,0) -- (0,0.39) .. controls (0.56,0.46) and (0.93,0.32) .. (1.35,0.4) -- (1.35,0) -- cycle;
    }
    \draw[black!25, line width=0.6pt, rounded corners=3pt] (0,0) rectangle (1.35, 0.92);
\end{scope}
\node[anchor=west, align=left, font=\fontsize{8.5}{10}\selectfont\sffamily\bfseries, inner sep=0pt, text=black!90] at (13.94, 4.21)
    {U.S. Standard};

\begin{scope}[shift={(12.48, 2.35)}]
    \clip[rounded corners=3pt] (0,0) rectangle (1.35, 0.92);
    \IfFileExists{midlat.pdf}{
        \node[inner sep=0pt, anchor=south west] at (0,0) {\includegraphics[width=1.35cm, height=0.92cm]{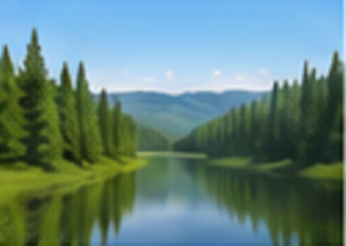}};
    }{
        \fill[cyan!35!blue!40] (0,0.34) rectangle (1.35, 0.92);
        \fill[teal!60!cyan!80] (0.32,0) -- (0.62,0.41) -- (0.69,0.41) -- (0.97,0) -- cycle;
        \fill[green!45!black] (0,0) -- (0,0.68) -- (0.25,0.41) -- (0.57,0) -- cycle;
        \fill[green!45!black] (1.35,0) -- (1.35,0.68) -- (1.04,0.41) -- (0.74,0) -- cycle;
    }
    \draw[black!25, line width=0.6pt, rounded corners=3pt] (0,0) rectangle (1.35, 0.92);
\end{scope}
\node[anchor=west, align=left, font=\fontsize{8.5}{10}\selectfont\sffamily\bfseries, inner sep=0pt, text=black!90] at (13.94, 2.81)
    {Midlatitude Summer};

\end{tikzpicture}%
}}
\caption{THz aerial communication link representation}
\label{fig:system_model}
\end{figure}

We consider an aerial communication link between the transmitter ($\mathrm{Tx}$) and the receiver ($\mathrm{Rx}$), operating in the THz band at altitudes $z_\mathrm{Tx}$ and $z_\mathrm{Rx}$ in kilometers (km) above sea level, respectively. As illustrated in Fig.~\ref{fig:system_model}, we consider three aerial communication scenarios spanning distinct altitude ranges---Dr2Dr, U2U, and H2H links---which are discussed in more detail in Section~\ref{subsec:dataset_generation}. Each link is described by the atmospheric profile $\mathbf{p}$, transmitter altitude $z = z_\mathrm{Tx}$ (km), link distance $l$ (km), zenith angle $\theta$ (degrees), and carrier frequency $f$ (THz). The atmospheric profile is represented using a one-hot vector $\mathbf{p} \in \{0,1\}^{4}$, where each element corresponds to one of the four standardized atmospheric profiles considered in this work (Tropical, Arctic Winter, U.S. Standard, and Midlatitude Summer) and identifies the atmospheric condition associated with the link. Following the link geometry, the receiver altitude is given by $z_{\mathrm{Rx}}=z+l\cos\theta$ under the flat-Earth approximation, whereas under the spherical-Earth model, it is expressed as
\begin{equation*}
z_{\mathrm{Rx}} =
\sqrt{(R_{\mathrm{E}}+z)^2+l^2+
2(R_{\mathrm{E}}+z)l\cos\theta}
-R_{\mathrm{E}},
\end{equation*}
where $R_{\mathrm{E}}=6370$~km denotes the default Earth curvature radius in~\cite{paine2024am}. The total path loss of the THz link in dB is expressed as the sum of the FSPL and the atmospheric absorption loss:
\begin{equation}
L_{\mathrm{total}}(\mathbf{p},z,l,\theta,f)
=
L_{\mathrm{FSPL}}(l,f)+L_{\mathrm{abs}}(\mathbf{p},z,l,\theta,f),
\label{eq:path_loss}
\end{equation}
where FSPL depends only on the link distance $l$ (km) and carrier frequency $f$ (THz) and is given by $L_{\mathrm{FSPL}}(l,f) = 152.45 + 20\log_{10}(fl)$. In contrast, the atmospheric absorption component depends on the propagation geometry, altitude, atmospheric profile, and frequency. It is obtained from the atmospheric transmittance $\tau$~\cite{paine2024am} and is expressed as
\begin{equation}
L_{\mathrm{abs}}(\mathbf{p},z,l,\theta,f)
=
-10\log_{10}
\tau(\mathbf{p},z,l,\theta,f),
\label{eq:abs_loss}
\end{equation}
where $0<\tau\leq1$. Across the THz band, molecular resonances of oxygen ($\mathrm{O_2}$) and water vapor ($\mathrm{H_2O}$) produce sharp attenuation peaks separated by smoother, lower-loss transmission windows~\cite{itu676}, creating frequency intervals with very different attenuation dynamics. To account for these different spectral behaviors, the evaluated THz bandwidth
is partitioned into a set of disjoint operational bands (OBs), denoted by $\mathrm{OB} = \{B_1, B_2, \dots, B_N\}$, which correspond to the smoother, low-absorption windows between resonance peaks, and absorption peak regions (PRs), which comprise the remaining frequency intervals containing the sharp molecular resonance peaks.

\section{Proposed Modeling Methods}
\label{sec:methods}

This section introduces the three proposed approaches for THz path loss modeling, namely, the 4D cascaded regression model, Physics-Anchored Residual Network (PARN), and Physics-Anchored Mixture-of-Experts (PA-MoE), detailing their formulations, key characteristics, and respective limitations.

\subsection{Four-Dimensional (4D) Cascaded Regression Model}
\label{subsec:new4d_regression}
Observing the findings in ~\cite{jorjani2026}, the $\theta$-adaptive provides an accurate approximation but does not yield a single closed-form expression. In the $\theta$-adaptive approach, atmospheric
transmittance is modeled through three consecutive regression
stages, capturing the distance and altitude dependencies
through exponential fitting and the frequency dependence
through polynomial fitting. This procedure is carried out
independently for each sampled zenith angle~$\theta$. Despite the relatively high accuracy of this approach, it does not yield a single closed-form expression with explicit zenith angle dependence, as a separate set of regression coefficients must be stored for each zenith angle within a given communication scenario, operational band, and atmospheric profile. In contrast, the $\theta$-agnostic approach provides a closed-form dependence on the zenith angle through the horizontal and vertical link distances, but yields lower accuracy than the
$\theta$-adaptive approach, particularly at lower altitudes
where atmospheric absorption is more pronounced. Stemming from these observations, in this paper, we suggest a middle-ground solution: a compact model with a closed-form expression for the zenith angle, eliminating the need for angle-specific coefficient sets while retaining much of the accuracy of the $\theta$-adaptive approach. Motivated by this, we propose a 4D regression model that successively captures the effects of distance, altitude, zenith angle, and frequency on atmospheric transmittance. Since the model is fitted separately for each atmospheric profile, the dependence on $\mathbf{p}$ is omitted for notational simplicity.

For a given atmospheric profile $\mathbf{p}$, communication scenario, and operational band, the proposed model starts from the Beer--Lambert form of atmospheric transmittance~\cite{itu676},
\begin{equation*}
\tau(z,l,\theta,f)
=
\exp\left[-\int_0^l \alpha(h(s),f)\,ds\right],
\end{equation*}
where $\alpha(h,f)$ is the local molecular absorption
coefficient at altitude $h$, and $h(s)$ denotes the
altitude along the propagation path, with $h(0)=z$.
Equivalently, the transmittance can be expressed as
$\tau=\exp(-\kappa_{\mathrm{eff}}l)$, where
$\kappa_{\mathrm{eff}}=l^{-1}\int_0^l\alpha(h(s),f)\,ds$
is the effective absorption coefficient, which in general depends on the link distance.
To obtain a compact regression model, we approximate
this coefficient by a distance-independent effective
absorption coefficient $\kappa(z,\theta,f)$, yielding
\begin{equation}
\tau(z,l,\theta,f)
\approx
\exp\left[-\kappa(z,\theta,f)l\right].
\label{eq:effective_kappa}
\end{equation}
This factorization is useful because it isolates the dominant distance dependence before fitting altitude, angle, and frequency. With this in mind, the proposed 4D cascaded regression model consists of four consecutive stages, as follows:
\subsubsection{Extraction of the Absorption Coefficient}

For each fixed $(z,\theta,f)$, the distance samples are used to estimate $\kappa$. Taking the natural logarithm of \eqref{eq:effective_kappa} gives a linear relation with zero intercept,
\begin{equation*}
-\ln \tau(z,l,\theta,f)
\approx
\kappa(z,\theta,f)l.
\end{equation*}
Therefore, the least-squares (LS) estimate is obtained from the distance vector
$\mathbf{l}=[l_1,\ldots,l_{N_l}]^\top$ and negative-log transmittance vector
 $\mathbf{y}=[-\ln\tau(l_1),\ldots,-\ln\tau(l_{N_l})]^\top$
as $\hat{\kappa}=\mathbf{l}^{\dagger}\mathbf{y}$,
where $N_l$ denotes the number of distance samples,
$(\cdot)^\top$ denotes the transpose operator, and
$(\cdot)^\dagger$ denotes the Moore--Penrose pseudoinverse,
defined as $\mathbf{X}^\dagger =
(\mathbf{X}^\top\mathbf{X})^{-1}\mathbf{X}^\top$.
\subsubsection{Exponential Fitting over Altitude}

For each $(\theta,f)$, the extracted absorption coefficient is modeled as
\begin{equation}
\kappa(z,\theta,f)
\approx
a_2(\theta,f)
\exp\left[b_2(\theta,f)z\right].
\label{eq:kappa_altitude}
\end{equation}
The parameters are obtained by linear LS after taking logarithms. The fitted $b_2$ values reveal relatively weak variation over $\theta$ and $f$ within each considered band and scenario. For compactness, $b_2$ is therefore replaced by its mean value $\bar{b}_2$. In contrast, $a_2$ retains a clear dependence on both $\theta$ and $f$.
\subsubsection{Exponential Modeling over Zenith Angle}

For each frequency, the dominant coefficient $a_2$ is observed to vary approximately exponentially with zenith angle,
\begin{equation}
a_2(\theta,f)
\approx
a_3(f)
\exp\left[b_3(f)\theta\right].
\label{eq:a2_angle}
\end{equation}
This relation is again fitted in the logarithmic domain. The fitted $b_3(f)$ values vary only mildly over frequency within a selected band, so $b_3$ is replaced by its mean $\bar{b}_3$. This stage is the main distinction from the $\theta$-agnostic model in~\cite{jorjani2026}, since $\theta$ enters the approximation directly rather than only through $l\sin{\theta}$ and $l\cos{\theta}$.
\subsubsection{Polynomial Modeling over Frequency}

The remaining frequency dependence is assigned to $a_3(f)$ and approximated by a degree-$P$ polynomial,
\begin{equation}
\hat{a}_3(f)
=
\!\left(\, \sum_{p=0}^{P} \lambda_p f^p\right)^+,
\label{eq:a3_frequency}
\end{equation}
with the polynomial coefficients $\lambda_p$ obtained by linear LS, and $x^+\triangleq\max(x,0)$. The non-negativity of~\eqref{eq:a3_frequency} ensures a physically valid transmittance ($\hat{\tau} \leq 1$) across each evaluation band.

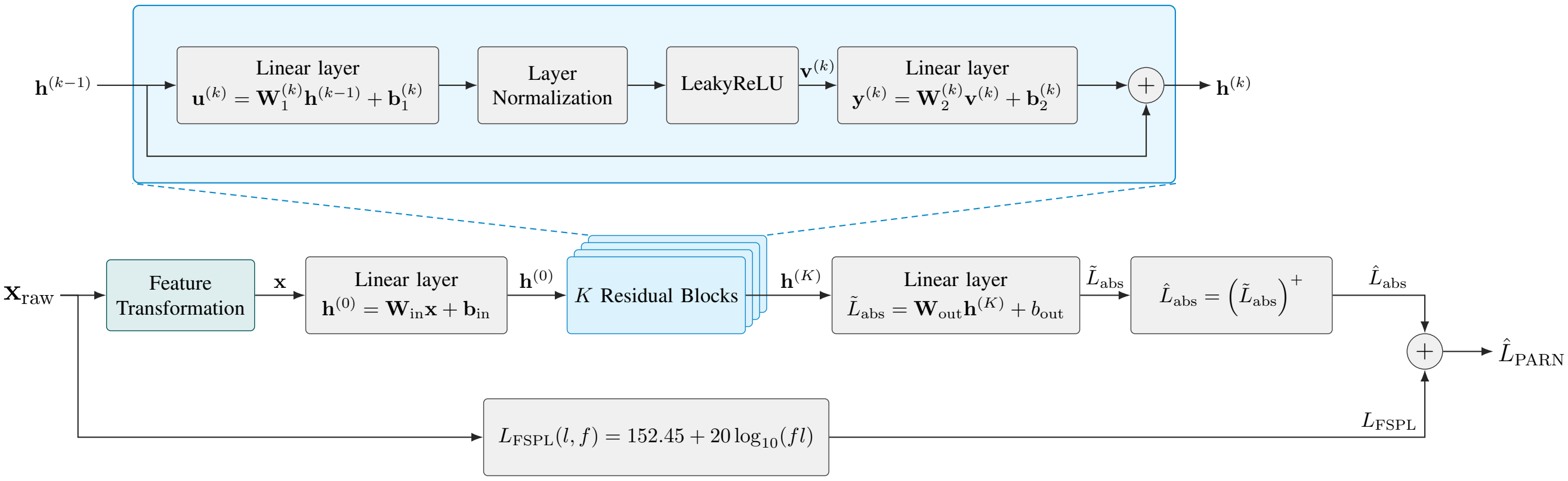
\begin{figure*}[!t]
\centering
\resizebox{0.96\textwidth}{!}{%
\begin{tikzpicture}[
    >=Latex,
    font=\normalsize,
    plain/.style={
        inner sep=2pt,
        align=center,
        font=\normalsize
    },
    inp/.style={
        draw=black!75,
        fill=gray!12!white,
        rounded corners=1.5pt,
        minimum width=0.90cm,
        minimum height=0.50cm,
        inner sep=1pt,
        align=center
    },
    feat/.style={
        draw=teal!65!black,
        fill=teal!13!white,
        rounded corners=2pt,
        minimum width=2.5cm,
        minimum height=1.2cm,
        align=center
    },
    resblock/.style={
        draw=cyan!60!blue!85,
        fill=cyan!12!white,
        rounded corners=2pt,
        minimum height=1.3cm,
        minimum width=2.45cm,
        align=center
    },
    opbox/.style={
        draw=black!75,
        fill=gray!12!white,
        rounded corners=2pt,
        minimum height=1.3cm,
        inner xsep=7pt,
        inner ysep=4pt,
        align=center
    },
    sum/.style={
        circle,
        draw=black!80,
        fill=gray!12!white,
        minimum size=0.6cm,
        inner sep=0pt,
        font=\large\bfseries
    },
    arrow/.style={->, >=Latex, semithick, draw=black!85},
    dasharrow/.style={->, >=Latex, semithick, densely dashed, draw=black!75}
]

\node[plain, font=\Large] (xraw) at (0, 0.0) {$\mathbf{x}_{\mathrm{raw}}$};
\node[feat] (ft) at (2.55, 0.0) {Feature\\Transformation};

\draw[arrow] (xraw.east) -- (ft.west);

\node[opbox, minimum width=3.4cm, right=0.85cm of ft] (lin0) {Linear layer\\[2pt] $\mathbf{h}^{(0)} = \mathbf{W}_{\mathrm{in}}\mathbf{x} + \mathbf{b}_{\mathrm{in}}$};
\draw[arrow] (ft.east) -- node[above] {$\mathbf{x}$} (lin0.west);

\coordinate[right=1.0cm of lin0.east] (res_west);
\node[resblock, anchor=west] (res4_bg) at ([shift={(0.36, 0.36)}]res_west) {\phantom{$K$ Residual Blocks}};
\node[resblock, anchor=west] (res3_bg) at ([shift={(0.24, 0.24)}]res_west) {\phantom{$K$ Residual Blocks}};
\node[resblock, anchor=west] (res2_bg) at ([shift={(0.12, 0.12)}]res_west) {\phantom{$K$ Residual Blocks}};
\node[resblock, anchor=west] (res1_fg) at (res_west) {$K$ Residual Blocks};

\draw[arrow] (lin0.east) -- node[above] {$\mathbf{h}^{(0)}$} (res1_fg.west);

\node[opbox, minimum width=3.4cm, right=1.45cm of res1_fg] (linout) {Linear layer\\[2pt] $\tilde{L}_{\mathrm{abs}} = \mathbf{W}_{\mathrm{out}}\mathbf{h}^{(K)} + b_{\mathrm{out}}$};
\draw[arrow] (res1_fg.east) -- node[above, pos=0.65] {$\mathbf{h}^{(K)}$} (linout.west);

\node[opbox, minimum width=3.4cm, right=0.85cm of linout] (maxl) {$\hat{L}_{\mathrm{abs}} = \left(\tilde{L}_{\mathrm{abs}}\right)^+$};
\draw[arrow] (linout.east) -- node[above] {$\tilde{L}_{\mathrm{abs}}$} (maxl.west);

\node[sum, right=1.25cm of maxl, yshift=-0.95cm] (sumtotal) {$+$};
\node[plain, font=\large, right=0.85cm of sumtotal] (ltotal) {$\hat{L}_{\mathrm{PARN}}$};

\draw[arrow] (maxl.east) -| (sumtotal.north) node[pos=0.3, above] {$\hat{L}_{\mathrm{abs}}$};
\draw[arrow] (sumtotal.east) -- (ltotal.west);

\node[opbox, minimum width=5.5cm] (fspl) at (res1_fg.center |- 0, -2.4) {$L_{\mathrm{FSPL}}(l,f) = 152.45 + 20\log_{10}(fl)$};

\draw[arrow] (xraw.east) -- ++(0.3, 0) |- ([yshift=0.0cm]fspl.west);
\draw[arrow] (fspl.east) -| (sumtotal.south) node[pos=0.47, above] {$L_{\mathrm{FSPL}}$};

\node[
    draw=cyan!60!blue!85,
    solid,
    semithick,
    fill=cyan!8!white,
    rounded corners=3pt,
    minimum width=17.6cm,
    minimum height=3.0cm
] (zoombox) at (10.55, 3.40) {};

\node[opbox, minimum width=3.4cm] (rlin1) at (4.70, 3.55) {Linear layer\\[2pt] $\mathbf{u}^{(k)} = \mathbf{W}_1^{(k)}\mathbf{h}^{(k-1)} + \mathbf{b}_1^{(k)}$};
\node[opbox, minimum width=2.4cm, right=0.65cm of rlin1] (rln) {Layer\\Normalization};
\node[opbox, minimum width=2.0cm, right=0.65cm of rln] (rlrelu) {LeakyReLU};
\node[opbox, minimum width=3.4cm, right=0.65cm of rlrelu] (rlin2) {Linear layer\\[2pt] $\mathbf{y}^{(k)} = \mathbf{W}_2^{(k)}\mathbf{v}^{(k)} + \mathbf{b}_2^{(k)}$};
\node[sum, right=0.85cm of rlin2] (rsum) {$+$};

\node[plain, left=0.6cm of zoombox.west |- rlin1]  (rin)  {$\mathbf{h}^{(k-1)}$};
\node[plain, right=0.6cm of zoombox.east |- rsum] (rout) {$\mathbf{h}^{(k)}$};

\coordinate (rbranch) at ([xshift=-0.5cm]rlin1.west);

\draw[arrow] (rin.east) -- (rlin1.west);
\draw[arrow] (rlin1.east) -- (rln.west);
\draw[arrow] (rln.east) -- (rlrelu.west);
\draw[arrow] (rlrelu.east) -- node[above] {$\mathbf{v}^{(k)}$} (rlin2.west);
\draw[arrow] (rlin2.east) -- (rsum.west);
\draw[arrow] (rsum.east) -- (rout.west);
\draw[arrow] (rbranch) -- ++(0, -1.2) -| (rsum.south);

\draw[cyan!60!blue!85, densely dashed, semithick] (res4_bg.north west) -- (zoombox.south west);
\draw[cyan!60!blue!85, densely dashed, semithick] (res4_bg.north east) -- (zoombox.south east);

\end{tikzpicture}%
}
\caption{High-level architecture of PARN}
\label{fig:parn}
\end{figure*}

\begin{figure}[!t]
\centering
\resizebox{0.80\columnwidth}{!}{%
\begin{tikzpicture}[
    >=Latex,
    semithick,
    font=\normalsize,
    plain/.style={
        inner sep=3pt,
        align=center,
        font=\normalsize
    },
    parambox/.style={
        rectangle,
        draw=teal!65!black,
        fill=teal!13!white,
        rounded corners=3pt,
        minimum height=1.15cm,
        inner sep=6pt,
        align=center
    },
    mathnode/.style={
        circle,
        draw=black!80,
        fill=gray!12!white,
        inner sep=0pt,
        minimum size=0.58cm,
        font=\large\bfseries
    },
    bankbox_sin/.style={
        rectangle,
        draw=black!75,
        fill=gray!12!white,
        rounded corners=3pt,
        minimum width=3.8cm,
        minimum height=2.6cm
    },
    bankbox_cos/.style={
        rectangle,
        draw=black!75,
        fill=gray!12!white,
        rounded corners=3pt,
        minimum width=3.8cm,
        minimum height=2.6cm
    },
    arrow/.style={
        ->,
        >=Latex,
        semithick,
        draw=black!85
    }
]

    \node[plain, font=\large] (input) at (1.5, 0) {$f_{\mathrm{norm}}$};

    \node[mathnode] (mult) at (3.4, 0) {$\times$};

    \draw[arrow] (input.east) -- (mult.west);

    \node[parambox] (params) at (3.4, -2.75) {Learnable Frequencies\\[2pt] $\boldsymbol{\omega} \in \mathbb{R}^{N_{\mathrm{FF}}}$};

    \draw[arrow] (params.north) -- (mult.south);

    \coordinate (split) at (4.7, 0);
    \draw[semithick, draw=black!85] (mult.east) -- (split) node[midway, above] {$\mathbf{q}$};

    \node[bankbox_sin] (sin_bank) at (7.4, 1.65) {};
    \node[above=2pt of sin_bank.north, font=\normalsize] {Sine Basis $\sin(\mathbf{q})$};

    \begin{scope}[shift={(7.4, 1.65)}]
        \draw[black!20, thin] (-1.5, 0.65) -- (1.5, 0.65);
        \draw[black!20, thin] (-1.5, 0.0)  -- (1.5, 0.0);
        \draw[black!20, thin] (-1.5,-0.65) -- (1.5,-0.65);
        \draw[cyan!60!blue!90, semithick, smooth, samples=60,  domain=-1.35:1.35] plot (\x,{0.65+0.22*sin(\x*120)});
        \draw[cyan!60!blue!75, semithick, smooth, samples=100, domain=-1.35:1.35] plot (\x,{0.0+0.22*sin(\x*240)});
        \draw[cyan!60!blue!60, semithick, smooth, samples=150, domain=-1.35:1.35] plot (\x,{-0.65+0.22*sin(\x*480)});
        \node[font=\normalsize\bfseries, text=black!70] at (0,-0.98) {$\vdots$};
    \end{scope}

    \node[bankbox_cos] (cos_bank) at (7.4, -1.65) {};
    \node[above=2pt of cos_bank.north, font=\normalsize] {Cosine Basis $\cos(\mathbf{q})$};

    \begin{scope}[shift={(7.4, -1.65)}]
        \draw[black!20, thin] (-1.5, 0.65) -- (1.5, 0.65);
        \draw[black!20, thin] (-1.5, 0.0)  -- (1.5, 0.0);
        \draw[black!20, thin] (-1.5,-0.65) -- (1.5,-0.65);
        \draw[teal!80!black, semithick, smooth, samples=60,  domain=-1.35:1.35] plot (\x,{0.65+0.22*cos(\x*120)});
        \draw[teal!65!black, semithick, smooth, samples=100, domain=-1.35:1.35] plot (\x,{0.0+0.22*cos(\x*240)});
        \draw[teal!50!black, semithick, smooth, samples=150, domain=-1.35:1.35] plot (\x,{-0.65+0.22*cos(\x*480)});
        \node[font=\normalsize\bfseries, text=black!70] at (0,-0.98) {$\vdots$};
    \end{scope}

    \draw[arrow] (split) |- (sin_bank.west);
    \draw[arrow] (split) |- (cos_bank.west);

    \coordinate (merge) at (10.1, 0);
    \node[plain, font=\large] (fpe) at (11.15, 0) {$\mathbf{f}_{\mathrm{PE}}$};

    \draw[semithick, draw=black!85] (sin_bank.east) -| (merge);
    \draw[semithick, draw=black!85] (cos_bank.east) -| (merge);
    \draw[arrow] (merge) -- (fpe.west);

\end{tikzpicture}%
}
\caption{Feature transformation in PARN: Trainable Fourier feature embedding}
\label{fig:fourier_embedding}
\end{figure}
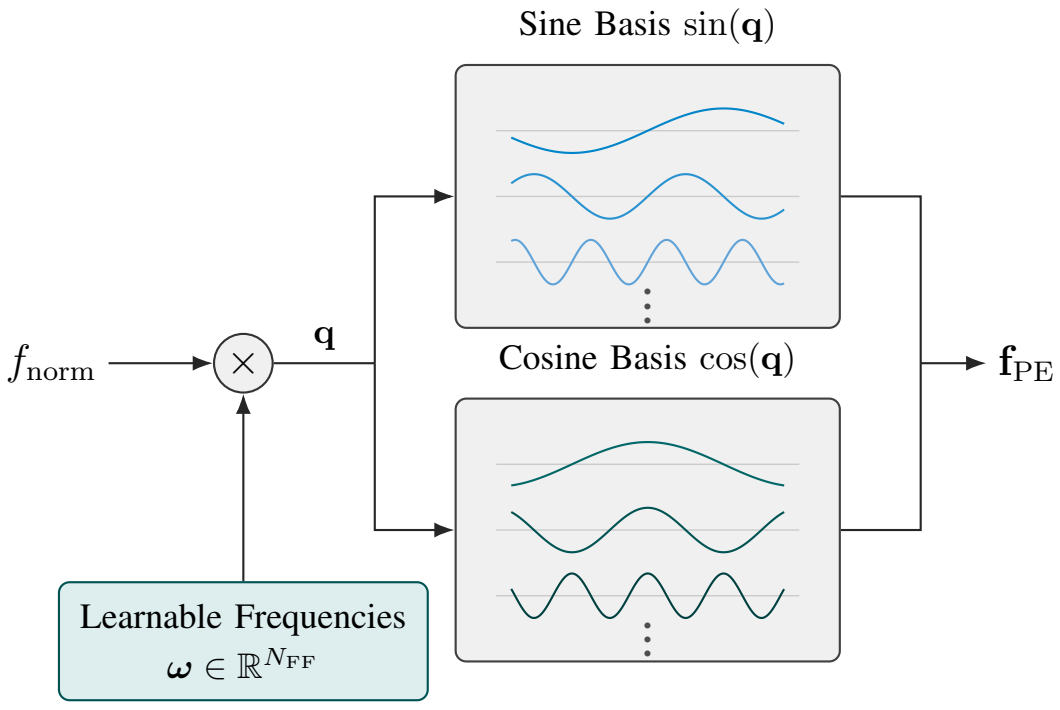

\subsubsection*{Final Transmittance and Path Loss Model}

Combining the four stages gives the reconstructed absorption coefficient
\begin{equation}
\hat{\kappa}(z,\theta,f)
=
\left(\sum_{p=0}^{P}
\lambda_p f^p\right)^+ \exp\left(
\bar{b}_3\theta+\bar{b}_2z
\right),
\label{eq:kappa_final}
\end{equation}
and transmittance
\begin{equation}
\hat{\tau}(z,l,\theta,f)
=
\exp
\left\{
-l
\left(
\sum_{p=0}^{P}
\lambda_p f^p
\right)^+
\exp\left(
\bar{b}_3\theta+\bar{b}_2z
\right)
\right\}.
\label{eq:tau_final}
\end{equation}

Substitution into~\eqref{eq:abs_loss} and then into~\eqref{eq:path_loss}
produces a direct closed-form path loss model,
\begin{equation}
\resizebox{0.88\columnwidth}{!}{$\displaystyle
\hat{L}_{\mathrm{total}} = 152.45 + 20\log_{10}(fl) + \frac{10}{\ln 10}\,l\,\hat{a}_3(f)\exp(\bar{b}_3\theta+\bar{b}_2 z),
$}
\label{eq:pathloss_final}
\end{equation}
where $\hat{a}_3(f)$ is given in~\eqref{eq:a3_frequency}.
Equation~\eqref{eq:pathloss_final} provides the proposed closed-form 4D path loss approximation. For a given scenario, operational band, and atmospheric profile, the total path loss is evaluated from one polynomial, one scalar exponential, and one logarithm.

\subsection{Physics-Anchored Residual Network (PARN)}
\label{subsec:parn}

Although the proposed 4D regression model offers a compact representation of path loss, it still requires separate parameterizations for different frequency sub-bands and atmospheric profiles. In addition, the wide ranges of link distances and altitudes across the considered aerial scenarios make it challenging for a single regression model to remain accurate under all link conditions. Moreover, due to its simple formulation, the proposed 4D regression model performs well mainly within each operational band, but it struggles to model wider frequency bands containing absorption peaks. PARN addresses these limitations by learning atmospheric absorption over the entire evaluated frequency range ($0.1$--$1.0$~THz), considering all four atmospheric profiles, as well as all three aerial scenarios using a single model. The overall architecture of PARN is illustrated in Fig.~\ref{fig:parn}, and its input representation, residual backbone, and training procedure are described next.

\subsubsection{Feature Transformation}
\label{subsubsec:input_encoding}

As the first stage of PARN, feature transformation maps the raw link parameters into a higher-dimensional feature representation for the residual network, incorporating the trainable Fourier feature embedding illustrated in Fig.~\ref{fig:fourier_embedding}. For an arbitrary aerial link, the raw input to PARN is defined as $\mathbf{x}_{\mathrm{raw}} = \left[ f, z, l, \theta, \mathbf{p}^{\top} \right]^{\top} \in \mathbb{R}^{8}$. For numerical stability, the spatial variables $z$ and $l$ are first logarithmically compressed and then standardized using their $Z$-scores:
\begin{equation*}
    \check{z} = \frac{\ln(1+z) - \mu_z}{\sigma_z}, \qquad
    \check{l} = \frac{\ln(1+l) - \mu_l}{\sigma_l},
\end{equation*}
where $\mu_z$ and $\sigma_z$ denote the sample mean and standard deviation of $\ln(1+z)$, and $\mu_l$ and $\sigma_l$ denote the sample mean and standard deviation of $\ln(1+l)$, all computed exclusively from the training set and kept fixed during training and inference. The logarithmic step reduces the effect of the wide dynamic range of $z$ and $l$, while standardization brings them to a comparable scale. Using training-set statistics also prevents information from the test set from entering the feature transformation.
To encode the zenith-angle dependence smoothly, $\theta$ is converted to radians ($\theta_{\mathrm{rad}}$) and represented by its first-order harmonic features $[\sin\theta_{\mathrm{rad}}, \cos\theta_{\mathrm{rad}}]^{\top} \in \mathbb{R}^{2}$. Frequency requires a richer representation because atmospheric absorption changes rapidly and non-smoothly across the THz spectrum. To capture these variations, PARN uses a trainable Fourier feature embedding~\cite{tancik2020fourier} to map the one-dimensional frequency coordinate into a higher-dimensional spectral representation. The frequency is first normalized to the unit interval $f_{\mathrm{norm}} = (f - 0.1)/0.9 \in [0, 1]$. The normalized frequency is then projected using a set of $N_{\mathrm{FF}}$ learnable frequency multipliers:
\begin{equation*}
    \mathbf{q} = \boldsymbol{\omega} f_{\mathrm{norm}}, \qquad
    \boldsymbol{\omega} = [\omega_1, \dots, \omega_{N_{\mathrm{FF}}}]^{\top}
    \in \mathbb{R}^{N_{\mathrm{FF}}},
\end{equation*}
and mapped to paired sine and cosine features $\mathbf{f}_{\mathrm{PE}} = [\sin(\mathbf{q})^{\top} , \cos(\mathbf{q})^{\top} ]^{\top} \in \mathbb{R}^{2N_{\mathrm{FF}}}$. The multipliers are initialized with the normal distribution as $\boldsymbol{\omega} \sim \mathcal{N}\!\left(\mathbf{0},\sigma_{\omega}^2\mathbf{I}\right)$, where $\sigma_{\omega}$ is the initialization standard deviation and $\mathbf{I} \in \mathbb{R}^{N_{\mathrm{FF}} \times N_{\mathrm{FF}}}$ is the identity matrix, and are optimized jointly with the network parameters through backpropagation. The spectral basis is therefore learned rather than fixed in advance, allowing the embedding to adapt to the spectral structure of the atmospheric absorption data. Finally, all transformed features are concatenated to form the complete encoded feature vector:
\begin{equation}
    \mathbf{x} = [\check{z}, \check{l}, \sin \theta_{\mathrm{rad}}, \cos \theta_{\mathrm{rad}}, f_{\mathrm{norm}}, \mathbf{f}_{\mathrm{PE}}^\top, \mathbf{p}^\top]^\top \in \mathbb{R}^{d_{\mathrm{in}}},
    \label{eq:unified_input_vector}
\end{equation}
where $d_{\mathrm{in}} = 9 + 2N_{\mathrm{FF}}$ is the total encoded feature dimension.

\subsubsection{Residual Blocks}
\label{subsubsec:residual_backbone}
The feature representation $\mathbf{x}$ in~\eqref{eq:unified_input_vector} is first projected into a latent space of dimension $d_h$:
\begin{equation}
    \mathbf{h}^{(0)} = \mathbf{W}_{\mathrm{in}} \mathbf{x} + \mathbf{b}_{\mathrm{in}},
    \label{eq:input_projection}
\end{equation}
where $\mathbf{W}_{\mathrm{in}} \in \mathbb{R}^{d_h \times d_{\mathrm{in}}}$ and $\mathbf{b}_{\mathrm{in}} \in \mathbb{R}^{d_h}$ denote the learnable weight matrix and bias vector of the input linear layer, respectively. The resulting representation is processed by $K$ layer-normalized residual blocks~\cite{he2016deep}, as shown in Fig.~\ref{fig:parn}. For the $k$-th block, $k \in \{1, 2, \dots, K\}$, the transformation is
\begin{subequations}
\begin{align}
    \mathbf{u}^{(k)} &= \mathbf{W}_1^{(k)} \mathbf{h}^{(k-1)} + \mathbf{b}_1^{(k)}, \\
    \mathbf{v}^{(k)} &= \phi\left(\mathrm{LN}\left(\mathbf{u}^{(k)}\right)\right), \\
    \mathbf{h}^{(k)} &= \mathbf{h}^{(k-1)} + \left(\mathbf{W}_2^{(k)}\mathbf{v}^{(k)}+\mathbf{b}_2^{(k)}\right),
\end{align}
\label{eq:block_residual}
\end{subequations}

\noindent where $\mathbf{W}_1^{(k)}, \mathbf{W}_2^{(k)} \in \mathbb{R}^{d_h \times d_h}$ and $\mathbf{b}_1^{(k)}, \mathbf{b}_2^{(k)} \in \mathbb{R}^{d_h}$ are the weight matrices and bias vectors of the $k$-th residual block, $\mathrm{LN}(\cdot)$ denotes Layer Normalization~\cite{ba2016layer}, and $\phi(\cdot)$ is the element-wise LeakyReLU activation function~\cite{maas2013rectifier}, defined as $\phi(u) = \max(0.01 u, u)$. The final latent representation is mapped to an unconstrained scalar absorption estimate
\begin{equation}
    \tilde{L}_{\mathrm{abs}} = \mathbf{W}_{\mathrm{out}}\mathbf{h}^{(K)} + b_{\mathrm{out}},
    \label{eq:output_projection}
\end{equation}
where $\mathbf{W}_{\mathrm{out}} \in \mathbb{R}^{1 \times d_h}$ and $b_{\mathrm{out}} \in \mathbb{R}$ are the output layer weight matrix and scalar bias, respectively. Since atmospheric absorption is non-negative, a hard non-negativity constraint is imposed on the output,
\begin{equation}
    \hat{L}_{\mathrm{abs}} = \left(\tilde{L}_\mathrm{abs}\right)^{+} \geq 0 \quad [\mathrm{dB}],
    \label{eq:clamp_op}
\end{equation}
and the total path loss prediction $\hat{L}_{\mathrm{PARN}}$ is obtained as the sum of $\hat{L}_{\mathrm{abs}}$
and $L_{\mathrm{FSPL}}(l,f)$, according to~\eqref{eq:path_loss}.

\subsubsection{Training Objective}
\label{subsubsec:training_objective}

PARN is trained by minimizing the Huber loss~\cite{huber1964} between the reference and predicted total path loss over mini-batches of size $N_{\mathrm{batch}}$:
\begin{equation*}
    \mathcal{L}_{\mathrm{batch}} =
    \frac{1}{N_{\mathrm{batch}}}
    \sum_{i=1}^{N_{\mathrm{batch}}}
    \mathcal{L}_{\delta}
    \left(
        L_{\mathrm{total},i} - \hat{L}_{\mathrm{PARN},i}
    \right),
\end{equation*}
where the Huber loss with threshold $\delta$ is defined as
\begin{equation}
    \mathcal{L}_{\delta}(e) =
    \begin{cases}
        \frac{1}{2}e^2, & |e| \leq \delta, \\[4pt]
        \delta\left(|e| - \frac{1}{2}\delta\right), & |e| > \delta.
    \end{cases}
    \label{eq:huber_loss_func}
\end{equation}
The quadratic region emphasizes small prediction errors, while the linear region reduces the impact of larger residuals near sharp molecular absorption resonances. The network is optimized using AdamW~\cite{loshchilov2018decoupled}, with the learning rate decayed smoothly from $\eta_0$ to zero over $T$ epochs via a cosine annealing schedule~\cite{loshchilov2017sgdr}:
\begin{equation*}
    \eta_t =
    \frac{1}{2}\eta_0
    \left(
        1 + \cos\left(\frac{\pi t}{T}\right)
    \right),
    \qquad 0 \leq t \leq T.
\end{equation*}

\subsection{Physics-Anchored Mixture-of-Experts (PA-MoE)}
\label{subsec:pa_moe}

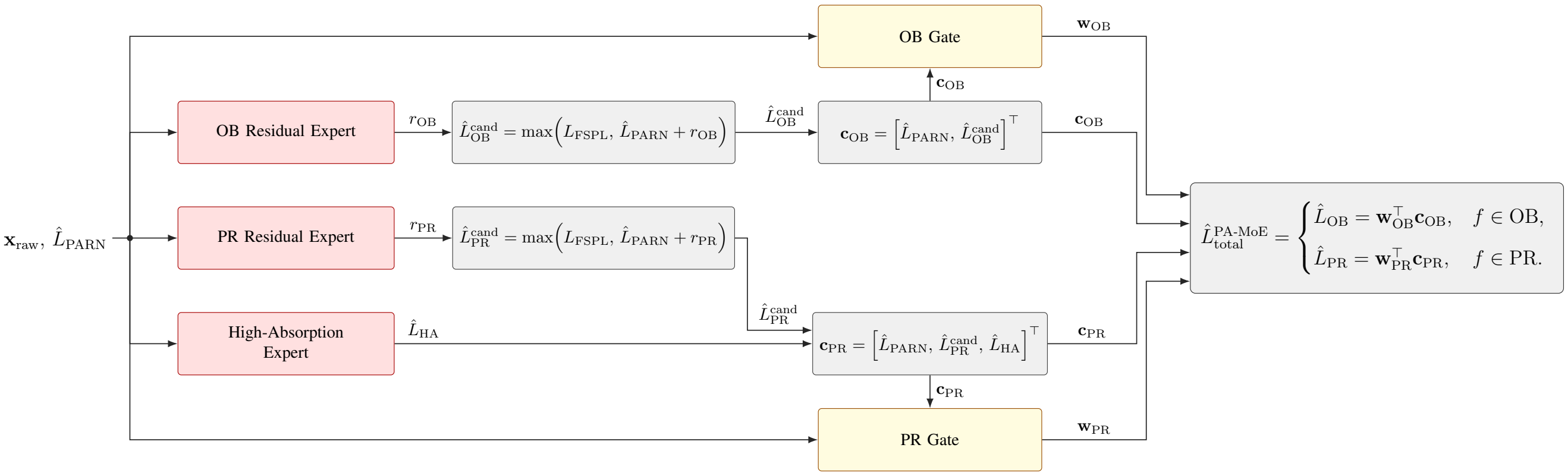
\begin{figure*}[!t]
\centering
\resizebox{0.96\textwidth}{!}{%
\begin{tikzpicture}[
    >=Latex,
    font=\normalsize,
    plain/.style={
        inner sep=3pt,
        align=center,
        font=\normalsize
    },
    expert/.style={
        draw=red!65!black,
        fill=red!12!white,
        rounded corners=2pt,
        align=center,
        minimum height=1.3cm,
        minimum width=4.5cm,
        inner sep=4pt,
        font=\normalsize
    },
    opbox/.style={
        draw=black!75,
        fill=gray!12!white,
        rounded corners=2pt,
        align=center,
        minimum height=1.3cm,
        minimum width=4.65cm,
        inner sep=4pt,
        font=\normalsize
    },
    gate/.style={
        draw=orange!60!black,
        fill=yellow!15!white,
        rounded corners=2pt,
        align=center,
        minimum height=1.3cm,
        minimum width=4.65cm,
        inner sep=4pt,
        font=\normalsize
    },
    finalbox/.style={
        draw=black!80,
        fill=gray!12!white,
        rounded corners=3pt,
        minimum height=2.3cm,
        minimum width=4.3cm,
        inner sep=6pt,
        align=center,
        font=\large
    },
    flow/.style={->, >=Latex, semithick, draw=black!85},
    wflow/.style={->, >=Latex, semithick, draw=black!85}
]

\node[plain, font=\large] (xraw) at (0, 0.0) {$\mathbf{x}_{\mathrm{raw}},\, \hat{L}_{\mathrm{PARN}}$};

\node[expert] (ob) at (4.8,  2.2) {OB Residual Expert};
\node[expert] (pr) at (4.8,  0.0) {PR Residual Expert};
\node[expert] (ha) at (4.8, -2.2) {High-Absorption\\Expert};

\coordinate (xbus) at (1.55, 0.0);
\draw[semithick, draw=black!85] (xraw.east) -- (xbus);
\fill[black!85] (xbus) circle (1.8pt);

\draw[flow] (xbus) |- (ob.west);
\draw[flow] (xbus) -- (pr.west);
\draw[flow] (xbus) |- (ha.west);

\node[opbox] (cob) at (11.2,  2.2) {$\hat{L}_{\mathrm{OB}}^{\mathrm{cand}} = \max\!\left(L_{\mathrm{FSPL}},\, \hat{L}_{\mathrm{PARN}} + r_{\mathrm{OB}}\right)$};
\node[opbox] (cpr) at (11.2,  0.0) {$\hat{L}_{\mathrm{PR}}^{\mathrm{cand}} = \max\!\left(L_{\mathrm{FSPL}},\, \hat{L}_{\mathrm{PARN}} + r_{\mathrm{PR}}\right)$};

\draw[flow] (ob.east) -- node[above, pos=0.5] {$r_{\mathrm{OB}}$} (cob.west);
\draw[flow] (pr.east) -- node[above, pos=0.5] {$r_{\mathrm{PR}}$} (cpr.west);

\node[gate]  (gob)    at (18.2,  4.2) {OB Gate};
\node[opbox] (cat_ob) at (18.2,  2.2) {$\mathbf{c}_{\mathrm{OB}} = \left[\hat{L}_{\mathrm{PARN}},\, \hat{L}_{\mathrm{OB}}^{\mathrm{cand}}\right]^{\top}$};

\node[opbox] (cat_pr) at (18.2, -2.2) {$\mathbf{c}_{\mathrm{PR}} = \left[\hat{L}_{\mathrm{PARN}},\, \hat{L}_{\mathrm{PR}}^{\mathrm{cand}},\, \hat{L}_{\mathrm{HA}}\right]^{\top}$};
\node[gate]  (gpr)    at (18.2, -4.2) {PR Gate};

\draw[flow] (xbus) |- (gob.west);
\draw[flow] (xbus) |- (gpr.west);

\draw[flow] (cob.east) -- node[above, pos=0.6] {$\hat{L}_{\mathrm{OB}}^{\mathrm{cand}}$} (cat_ob.west);
\draw[flow] (cpr.east) -- (14.4, 0.0) |- ([yshift=0.28cm]cat_pr.west) node[pos=0.74, above] {$\hat{L}_{\mathrm{PR}}^{\mathrm{cand}}$};
\draw[flow] (ha.east)  -- node[above, pos=0.07] {$\hat{L}_{\mathrm{HA}}$} (cat_pr.west);

\draw[flow] (cat_ob.north) -- node[right] {$\mathbf{c}_{\mathrm{OB}}$} (gob.south);
\draw[flow] (cat_pr.south) -- node[right] {$\mathbf{c}_{\mathrm{PR}}$} (gpr.north);

\node[finalbox] (final) at (27.5, 0.0) {
    $\hat{L}_{\mathrm{total}}^{\mathrm{PA\text{-}MoE}} =
    \begin{cases}
        \hat{L}_{\mathrm{OB}} = \mathbf{w}_{\mathrm{OB}}^{\top}\mathbf{c}_{\mathrm{OB}}, & f \in \mathrm{OB}, \\[8pt]
        \hat{L}_{\mathrm{PR}} = \mathbf{w}_{\mathrm{PR}}^{\top}\mathbf{c}_{\mathrm{PR}}, & f \in \mathrm{PR}.
    \end{cases}$
};

\draw[wflow] (gob.east)    -- node[above] {$\mathbf{w}_{\mathrm{OB}}$} (22.7,  4.2) |- ([yshift=0.9cm]final.west);
\draw[flow]  (cat_ob.east) -- node[above] {$\mathbf{c}_{\mathrm{OB}}$} (22.5,  2.2) |- ([yshift=0.3cm]final.west);

\draw[flow]  (cat_pr.east) -- node[above] {$\mathbf{c}_{\mathrm{PR}}$} (22.5, -2.2) |- ([yshift=-0.3cm]final.west);
\draw[wflow] (gpr.east)    -- node[above] {$\mathbf{w}_{\mathrm{PR}}$} (22.7, -4.2) |- ([yshift=-0.9cm]final.west);

\end{tikzpicture}%
}
\caption{High-level architecture of PA-MoE}
\label{fig:amitis_architecture}
\end{figure*}

Although PARN captures global broadband path loss trends using a single network, the OBs and PRs have different spectral behaviors. Attenuation changes smoothly across each $\mathrm{OB}$, while molecular resonances lead to sharp attenuation spikes across each $\mathrm{PR}$. Using a single network with a fixed Huber threshold $\delta$ in~\eqref{eq:huber_loss_func} for both frequency regions creates a trade-off between achieving high accuracy in low-loss windows and maintaining sufficient gradient sensitivity near severe resonance peaks. To address this issue, we propose the PA-MoE architecture, illustrated in Fig.~\ref{fig:amitis_architecture}. PA-MoE keeps the pre-trained PARN model with frozen parameters to provide the base prediction $\hat{L}_{\mathrm{PARN}}$, and combines it with three expert networks using two regional gates~\cite{jacobs1991adaptive}, as explained next.

\begin{figure*}[!t]
\centering
\resizebox{0.98\textwidth}{!}{%
\begin{tikzpicture}[
    >=Latex,
    font=\normalsize,
    plain/.style={inner sep=3pt, align=center, font=\normalsize},
    col1box/.style={
        draw=teal!65!black,
        fill=teal!13!white,
        rounded corners=2pt,
        text width=2.45cm,
        minimum height=1.35cm,
        inner sep=4pt,
        align=center
    },
    col2box/.style={
        draw=black!75,
        fill=gray!12!white,
        rounded corners=2pt,
        text width=4.8cm,
        minimum height=1.35cm,
        inner sep=4pt,
        align=center
    },
    col3box/.style={
        draw=cyan!60!blue!85,
        fill=cyan!12!white,
        rounded corners=2pt,
        text width=2.45cm,
        minimum height=1.35cm,
        inner sep=4pt,
        align=center
    },
    col4box/.style={
        draw=black!75,
        fill=gray!12!white,
        rounded corners=2pt,
        text width=4.8cm,
        minimum height=1.35cm,
        inner sep=4pt,
        align=center
    },
    col5box/.style={
        draw=black!75,
        fill=gray!12!white,
        rounded corners=2pt,
        text width=2.75cm,
        minimum height=1.35cm,
        inner sep=4pt,
        align=center
    },
    arrow/.style={->, >=Latex, semithick, draw=black!85}
]

\node[anchor=east, font=\normalsize\bfseries] at (-0.6, 2.4) {(a)};
\node[plain] (ha_in) at (0.2, 2.4) {$\mathbf{x}_{\mathrm{raw}}$};
\node[col1box, right=0.95cm of ha_in] (ha_ft) {Feature\\Transformation};
\node[col2box, right=1.0cm of ha_ft]  (ha_l0) {Linear layer\\[2pt] $\mathbf{h}_{\mathrm{HA}}^{(0)} = \mathbf{W}_{\mathrm{in}}^{(\mathrm{HA})}\mathbf{x} + \mathbf{b}_{\mathrm{in}}^{(\mathrm{HA})}$};
\node[col3box, right=1.0cm of ha_l0]  (ha_res) {$K$ Residual Blocks};
\node[col4box, right=1.0cm of ha_res] (ha_lo) {Linear layer\\[2pt] $\tilde{L}_{\mathrm{abs}} = \mathbf{W}_{\mathrm{out}}^{(\mathrm{HA})}\mathbf{h}_{\mathrm{HA}}^{(K)} + b_{\mathrm{out}}^{(\mathrm{HA})}$};
\node[col5box, right=1.0cm of ha_lo]  (ha_cl) {$\left(\tilde{L}_{\mathrm{abs}}\right)^+ + L_{\mathrm{FSPL}}$};
\node[plain, font=\large, right=0.95cm of ha_cl] (ha_out) {$\hat{L}_{\mathrm{HA}}$};

\draw[arrow] (ha_in.east)  -- (ha_ft.west);
\draw[arrow] (ha_ft.east)  -- node[above] {$\mathbf{x}$} (ha_l0.west);
\draw[arrow] (ha_l0.east)  -- node[above] {$\mathbf{h}_{\mathrm{HA}}^{(0)}$} (ha_res.west);
\draw[arrow] (ha_res.east) -- node[above] {$\mathbf{h}_{\mathrm{HA}}^{(K)}$} (ha_lo.west);
\draw[arrow] (ha_lo.east)  -- node[above] {$\tilde{L}_{\mathrm{abs}}$} (ha_cl.west);
\draw[arrow] (ha_cl.east)  -- (ha_out.west);

\node[anchor=east, font=\normalsize\bfseries] at (-0.6, 0.2) {(b)};
\node[plain] (re_in) at (0.2, 0.2) {$\mathbf{x}_{\mathrm{raw}}$};
\node[col1box, right=0.95cm of re_in] (re_ft) {Feature\\Transformation};
\node[col2box, right=1.0cm of re_ft]  (re_l0) {Linear layer\\[2pt] $\mathbf{h}_{m}^{(0)} = \mathbf{W}_{\mathrm{in}}^{(m)}\mathbf{x} + \mathbf{b}_{\mathrm{in}}^{(m)}$};
\node[col3box, right=1.0cm of re_l0]  (re_res) {$K$ Residual Blocks};
\node[col4box, right=1.0cm of re_res] (re_lo) {Linear layer\\[2pt] $r_{m} = \mathbf{W}_{\mathrm{out}}^{(m)}\mathbf{h}_{m}^{(K)} + b_{\mathrm{out}}^{(m)}$};
\node[plain, font=\large, right=0.95cm of re_lo] (re_out) {$r_{m}$};

\draw[arrow] (re_in.east)  -- (re_ft.west);
\draw[arrow] (re_ft.east)  -- node[above] {$\mathbf{x}$} (re_l0.west);
\draw[arrow] (re_l0.east)  -- node[above] {$\mathbf{h}_{m}^{(0)}$} (re_res.west);
\draw[arrow] (re_res.east) -- node[above] {$\mathbf{h}_{m}^{(K)}$} (re_lo.west);
\draw[arrow] (re_lo.east)  -- (re_out.west);

\node[anchor=east, font=\normalsize\bfseries] at (-0.6, -2.0) {(c)};

\node[col1box] (ga_ft) at (ha_ft.center |- 0, -2.0) {Gate Input\\Construction};
\node[plain, left=0.95cm of {[yshift=0.3cm]ga_ft.west}]  (ga_in_x) {$\mathbf{x}_{\mathrm{raw}}$};
\node[plain, left=0.95cm of {[yshift=-0.3cm]ga_ft.west}] (ga_in_c) {$\mathbf{c}_{m}$};

\node[col2box, right=1.0cm of ga_ft]  (ga_l0) {Linear layer\\[2pt] $\mathbf{h}_{g,m}^{(0)} = \mathbf{W}_{g,\mathrm{in}}^{(m)}\mathbf{g}_{m} + \mathbf{b}_{g,\mathrm{in}}^{(m)}$};
\node[col3box, right=1.0cm of ga_l0]  (ga_res) {$K$ Residual Blocks};
\node[col4box, right=1.0cm of ga_res] (ga_lo) {Linear layer\\[2pt] $\mathbf{z}_{g,m} = \mathbf{W}_{g,\mathrm{out}}^{(m)}\mathbf{h}_{g,m}^{(K)} + \mathbf{b}_{g,\mathrm{out}}^{(m)}$};
\node[col5box, right=1.0cm of ga_lo]  (ga_sm) {Softmax};
\node[plain, font=\large, right=0.95cm of ga_sm] (ga_out) {$\mathbf{w}_{m}$};

\draw[arrow] (ga_in_x.east) -- ([yshift=0.3cm]ga_ft.west);
\draw[arrow] (ga_in_c.east) -- ([yshift=-0.3cm]ga_ft.west);

\draw[arrow] (ga_ft.east)  -- node[above] {$\mathbf{g}_{m}$} (ga_l0.west);
\draw[arrow] (ga_l0.east)  -- node[above] {$\mathbf{h}_{g,m}^{(0)}$} (ga_res.west);
\draw[arrow] (ga_res.east) -- node[above] {$\mathbf{h}_{g,m}^{(K)}$} (ga_lo.west);
\draw[arrow] (ga_lo.east)  -- node[above] {$\mathbf{z}_{g,m}$} (ga_sm.west);
\draw[arrow] (ga_sm.east)  -- (ga_out.west);

\end{tikzpicture}%
}
\caption{Experts and gates of the PA-MoE architecture: (a) High-Absorption Expert, (b) Residual Experts for region $m \in \{\mathrm{OB}, \mathrm{PR}\}$, and (c) Regional Gates for region $m \in \{\mathrm{OB}, \mathrm{PR}\}$. Both regional variants share an identical layer topology with independent trainable parameters.}
\label{fig:pamoe_subnetworks}
\end{figure*}
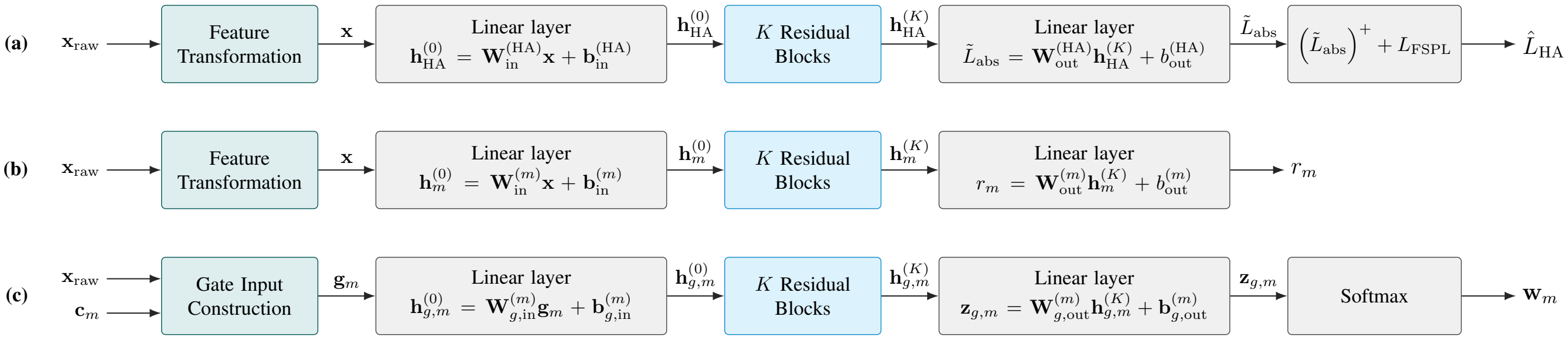

\subsubsection{Experts and Candidate Formulation}
\label{subsubsec:pamoe_experts}

As illustrated in Fig.~\ref{fig:amitis_architecture} and detailed in Fig.~\ref{fig:pamoe_subnetworks}(a)--(b), PA-MoE complements the frozen pre-trained PARN model with three trainable expert networks: a high-absorption expert, an OB residual expert, and a PR residual expert. All three experts receive the raw link vector $\mathbf{x}_{\mathrm{raw}}$ and use the feature transformation in~\eqref{eq:unified_input_vector}, the input projection in~\eqref{eq:input_projection}, and the $K$ residual blocks in~\eqref{eq:block_residual} with independent trainable parameters, while differing in their output formulations and specialized roles.

The high-absorption expert is designed to capture sharp attenuation peaks near molecular resonance centers in $\mathrm{PR}$, where atmospheric absorption can reach hundreds of decibels, causing gradients to saturate when a small Huber threshold $\delta$ is used in~\eqref{eq:huber_loss_func}. As shown in Fig.~\ref{fig:pamoe_subnetworks}(a), this expert follows the same output structure as PARN in~\eqref{eq:output_projection},~\eqref{eq:clamp_op}, and~\eqref{eq:path_loss} to produce the total path loss prediction $\hat{L}_{\mathrm{HA}}$. However, it is trained with a larger Huber threshold $\delta_{\mathrm{HA}} > \delta$ and assigns higher weights to high-loss samples, allowing it to better capture sharp absorption peaks.

The OB residual expert is designed to refine the base prediction $\hat{L}_{\mathrm{PARN}}$, which captures the global trend but can exhibit small local bias across individual sub-bands. As shown in Fig.~\ref{fig:pamoe_subnetworks}(b), this expert omits the non-negativity clamp in~\eqref{eq:clamp_op} and the FSPL addition in~\eqref{eq:path_loss} to output an unconstrained signed correction $r_{\mathrm{OB}}$ in dB:
\begin{equation*}
    r_{\mathrm{OB}} = \mathbf{W}_{\mathrm{out}}^{(\mathrm{OB})}\mathbf{h}_{\mathrm{OB}}^{(K)} + b_{\mathrm{out}}^{(\mathrm{OB})} \in \mathbb{R}.
\end{equation*}

The PR residual expert is designed to refine the base prediction across moderate attenuation slopes and resonance transitions within $\mathrm{PR}$. Similar to the OB residual expert, it uses the architecture in Fig.~\ref{fig:pamoe_subnetworks}(b) to output a signed dB refinement $r_{\mathrm{PR}}$ to $\hat{L}_{\mathrm{PARN}}$:
\begin{equation*}
    r_{\mathrm{PR}} = \mathbf{W}_{\mathrm{out}}^{(\mathrm{PR})}\mathbf{h}_{\mathrm{PR}}^{(K)} + b_{\mathrm{out}}^{(\mathrm{PR})} \in \mathbb{R}.
\end{equation*}

To satisfy the non-negative absorption constraint in~\eqref{eq:clamp_op}, each residual-corrected candidate is lower-bounded by $L_{\mathrm{FSPL}}(l,f)$:
\begin{subequations}
\begin{align}
    \hat{L}_{\mathrm{OB}}^{\mathrm{cand}} &= \max\!\left(L_{\mathrm{FSPL}}(l,f),\; \hat{L}_{\mathrm{PARN}} + r_{\mathrm{OB}}\right), \label{eq:cand_ob} \\
    \hat{L}_{\mathrm{PR}}^{\mathrm{cand}} &= \max\!\left(L_{\mathrm{FSPL}}(l,f),\; \hat{L}_{\mathrm{PARN}} + r_{\mathrm{PR}}\right). \label{eq:cand_pr}
\end{align}
\label{eq:cand_all}
\end{subequations}
As shown in Fig.~\ref{fig:amitis_architecture}, the candidate predictions are then assembled into the regional candidate vectors:
\begin{subequations}
\begin{align}
    \mathbf{c}_{\mathrm{OB}} &= \left[ \hat{L}_{\mathrm{PARN}},\; \hat{L}_{\mathrm{OB}}^{\mathrm{cand}} \right]^{\top} \in \mathbb{R}^{2}, \label{eq:cand_vec_ob} \\
    \mathbf{c}_{\mathrm{PR}} &= \left[ \hat{L}_{\mathrm{PARN}},\; \hat{L}_{\mathrm{PR}}^{\mathrm{cand}},\; \hat{L}_{\mathrm{HA}} \right]^{\top} \in \mathbb{R}^{3}. \label{eq:cand_vec_pr}
\end{align}
\label{eq:cand_vec_all}
\end{subequations}

\subsubsection{Regional Gates and Output Generation}
\label{subsubsec:pamoe_gates}
PA-MoE employs an OB gate and a PR gate to weight the candidates in~\eqref{eq:cand_vec_ob} and~\eqref{eq:cand_vec_pr} based on link geometry and inter-expert disagreement. As shown in Fig.~\ref{fig:amitis_architecture}, the OB gate receives $\mathbf{x}_{\mathrm{raw}}$ and $\mathbf{c}_{\mathrm{OB}}$, while the PR gate receives $\mathbf{x}_{\mathrm{raw}}$ and $\mathbf{c}_{\mathrm{PR}}$, constructing their respective input vectors $\mathbf{g}_{\mathrm{OB}}$ and $\mathbf{g}_{\mathrm{PR}}$ in three stages. In the first stage, each gate maps $\mathbf{x}_{\mathrm{raw}}$ into the $d_{\mathrm{in}}$-dimensional feature vector $\mathbf{x}$ defined in~\eqref{eq:unified_input_vector} by reusing the fixed normalization statistics and frozen Fourier multipliers $\boldsymbol{\omega}$ from the pre-trained PARN model. In the second stage, to align the large dynamic range of $\mathbf{c}_{\mathrm{OB}}$ and $\mathbf{c}_{\mathrm{PR}}$ with the unit-scaled features in $\mathbf{x}$, the candidate vectors are divided by the sample mean of the total path loss $\bar{L}_{\mathrm{train}}$ across the $N_{\mathrm{train}}$ training samples, yielding the normalized candidate vectors $\tilde{\mathbf{c}}_{\mathrm{OB}} = \mathbf{c}_{\mathrm{OB}} / \bar{L}_{\mathrm{train}}$ and $\tilde{\mathbf{c}}_{\mathrm{PR}} = \mathbf{c}_{\mathrm{PR}} / \bar{L}_{\mathrm{train}}$. In the third stage, to explicitly expose inter-expert disagreement to each gate, we compute the pairwise differences between the normalized candidates. For the two-candidate OB gate, this is the single normalized residual difference $\xi_{\mathrm{OB}} = (\hat{L}_{\mathrm{OB}}^{\mathrm{cand}} - \hat{L}_{\mathrm{PARN}}) / \bar{L}_{\mathrm{train}} \in \mathbb{R}$, whereas for the three-candidate PR gate, it is the three-element pairwise difference vector
\begin{equation*}
    \boldsymbol{\xi}_{\mathrm{PR}} = \frac{1}{\bar{L}_{\mathrm{train}}}
    \begin{bmatrix}
        \hat{L}_{\mathrm{PR}}^{\mathrm{cand}} - \hat{L}_{\mathrm{PARN}} \\[3pt]
        \hat{L}_{\mathrm{HA}} - \hat{L}_{\mathrm{PARN}} \\[3pt]
        \hat{L}_{\mathrm{HA}} - \hat{L}_{\mathrm{PR}}^{\mathrm{cand}}
    \end{bmatrix} \in \mathbb{R}^{3}.
\end{equation*}
Concatenating these three components yields the complete gate input vectors:
\begin{align*}
    \mathbf{g}_{\mathrm{OB}} &= \left[ \mathbf{x}^{\top},\; \tilde{\mathbf{c}}_{\mathrm{OB}}^{\top},\; \xi_{\mathrm{OB}} \right]^{\top} \in \mathbb{R}^{d_{\mathrm{in}}+3}, \\
    \mathbf{g}_{\mathrm{PR}} &= \left[ \mathbf{x}^{\top},\; \tilde{\mathbf{c}}_{\mathrm{PR}}^{\top},\; \boldsymbol{\xi}_{\mathrm{PR}}^{\top} \right]^{\top} \in \mathbb{R}^{d_{\mathrm{in}}+6}.
\end{align*}

As shown in Fig.~\ref{fig:pamoe_subnetworks}(c), the OB and PR gates project their respective inputs $\mathbf{g}_{\mathrm{OB}}$ and $\mathbf{g}_{\mathrm{PR}}$ into a $d_g$-dimensional hidden space via a linear layer and process the resulting representations through $K$ residual blocks of the form in~\eqref{eq:block_residual} to obtain the hidden vectors $\mathbf{h}_{g,\mathrm{OB}}^{(K)} \in \mathbb{R}^{d_g}$ and $\mathbf{h}_{g,\mathrm{PR}}^{(K)} \in \mathbb{R}^{d_g}$. Each gate then applies a linear output layer followed by the softmax function~\cite{bridle1990probabilistic} to compute the regional gating weights:
\begin{align*}
    \mathbf{w}_{\mathrm{OB}} &= \operatorname{softmax}\!\left(\mathbf{W}_{g,\mathrm{out}}^{(\mathrm{OB})}\mathbf{h}_{g,\mathrm{OB}}^{(K)} + \mathbf{b}_{g,\mathrm{out}}^{(\mathrm{OB})}\right) \in \mathbb{R}^{2}, \\
    \mathbf{w}_{\mathrm{PR}} &= \operatorname{softmax}\!\left(\mathbf{W}_{g,\mathrm{out}}^{(\mathrm{PR})}\mathbf{h}_{g,\mathrm{PR}}^{(K)} + \mathbf{b}_{g,\mathrm{out}}^{(\mathrm{PR})}\right) \in \mathbb{R}^{3},
\end{align*}
which guarantees that the weights in each region are non-negative and sum to unity. The final broadband path loss prediction is then obtained as
\begin{equation}
    \hat{L}_{\mathrm{total}}^{\mathrm{PA\text{-}MoE}} =
    \begin{cases}
        \hat{L}_{\mathrm{OB}} = \mathbf{w}_{\mathrm{OB}}^{\top}\mathbf{c}_{\mathrm{OB}}, & f \in \mathrm{OB}, \\[4pt]
        \hat{L}_{\mathrm{PR}} = \mathbf{w}_{\mathrm{PR}}^{\top}\mathbf{c}_{\mathrm{PR}}, & f \in \mathrm{PR}.
    \end{cases}
    \label{eq:pamoe_final}
\end{equation}

\subsubsection{Training Objective and Procedure}
\label{subsubsec:pamoe_training}

The training set is randomly partitioned into a disjoint expert-training subset and a held-out gate-training subset to prevent the gating networks from overfitting to in-sample expert errors, while the pre-trained PARN model remains frozen across all stages.
In the first stage, the high-absorption expert is trained on the expert-training subset. For each training link $i$, the reference absorption loss is $L_{\mathrm{abs},i}$. Let $\nu_{\mathrm{HA}}$ denote the $q_{\mathrm{HA}}$-quantile of $L_{\mathrm{abs}}$ across the expert-training subset, such that a fraction $q_{\mathrm{HA}} \in (0,1)$ of the training links satisfy $L_{\mathrm{abs},i} < \nu_{\mathrm{HA}}$ and the remaining $1 - q_{\mathrm{HA}}$ fraction corresponds to the links with the largest absorption loss, satisfying $L_{\mathrm{abs},i} \geq \nu_{\mathrm{HA}}$. Each sample $i$ is assigned a sample weight
\begin{equation*}
    \rho_i =
    \begin{cases}
        1 + \lambda_{\mathrm{HA}}, & L_{\mathrm{abs},i} \geq \nu_{\mathrm{HA}}, \\
        1, & L_{\mathrm{abs},i} < \nu_{\mathrm{HA}},
    \end{cases}
\end{equation*}
where $\lambda_{\mathrm{HA}} > 0$ is an upweighting factor, and the high-absorption expert minimizes the weighted Huber objective:
\begin{equation*}
    \mathcal{L}_{\mathrm{HA}} = \frac{1}{N_{\mathrm{batch}}}\sum_{i=1}^{N_{\mathrm{batch}}} \rho_i\,\mathcal{L}_{\delta_{\mathrm{HA}}}\!\left(L_{\mathrm{total},i} - \hat{L}_{\mathrm{HA},i}\right).
\end{equation*}

In the second stage, the OB and PR residual experts are trained separately using the expert-training samples from $f_i \in \mathrm{OB}$ and $f_i \in \mathrm{PR}$, respectively. Each expert is trained to optimize its candidate predictions, $\hat{L}_{\mathrm{OB},i}^{\mathrm{cand}}$ in~\eqref{eq:cand_ob} and $\hat{L}_{\mathrm{PR},i}^{\mathrm{cand}}$ in~\eqref{eq:cand_pr}. Let $\hat{L}_i$ denote the prediction of the expert being trained ($\hat{L}_{\mathrm{OB},i}^{\mathrm{cand}}$ or $\hat{L}_{\mathrm{PR},i}^{\mathrm{cand}}$). We define the module prediction error as $e_i = L_{\mathrm{total},i} - \hat{L}_i$ and the corresponding frozen PARN error as $e_{0,i} = L_{\mathrm{total},i} - \hat{L}_{\mathrm{PARN},i}$. Each residual expert is trained by minimizing the composite loss function:
\begin{equation*}
\resizebox{\columnwidth}{!}{$\displaystyle
    \mathcal{L}_{\mathrm{MoE}} = \frac{1}{N_{\mathrm{batch}}}\sum_{i=1}^{N_{\mathrm{batch}}} \left[ \mathcal{L}_{\delta}(e_i) +     \frac{\gamma_{\mathrm{rel}} e_i^2 +
    \gamma_{\mathrm{ref}}(e_i^2-e_{0,i}^2)^{+}}
    {\max(1,L_{\mathrm{total},i}^2)}
    \right],
$}
\end{equation*}
where $\gamma_{\mathrm{rel}} > 0$ and $\gamma_{\mathrm{ref}} > 0$ are weighting coefficients for the relative squared error term and the reference penalty relative to the frozen PARN prediction, respectively.

In the third stage, all experts are frozen, and the OB and PR gates are trained separately using the held-out gate-training samples from their respective frequency regions. The gates are trained to optimize the regional mixture predictions $\hat{L}_{\mathrm{OB},i}$ and $\hat{L}_{\mathrm{PR},i}$ in~\eqref{eq:pamoe_final}. This training is performed by minimizing the same composite loss function $\mathcal{L}_{\mathrm{MoE}}$ defined above, where $\hat{L}_i$ denotes the prediction of the gate module being trained ($\hat{L}_{\mathrm{OB},i}$ or $\hat{L}_{\mathrm{PR},i}$).
Each of the three terms in $\mathcal{L}_{\mathrm{MoE}}$ serves a distinct purpose: the Huber loss $\mathcal{L}_{\delta}(e_i)$ penalizes absolute dB errors while reducing the effect of extreme outliers; the relative squared error term $e_i^2 / \max(1, L_{\mathrm{total},i}^2)$ scales the error by the squared path loss magnitude, allowing short-range links with lower path loss and long-range or high-attenuation links with higher path loss to contribute more balanced gradients, consistent with the NRMSE evaluation metric defined in Section~\ref{subsec:perf_eval}; and the reference penalty $(e_i^2 - e_{0,i}^2)^+ / \max(1, L_{\mathrm{total},i}^2)$ is applied only when the module's squared error is higher than that of the pre-trained PARN model ($e_i^2 > e_{0,i}^2$). This encourages the residual refinements and gating mixtures to improve upon $\hat{L}_{\mathrm{PARN}}$. All PA-MoE networks are optimized using AdamW with cosine annealing, as described in Section~\ref{subsubsec:training_objective}.

\begin{figure*}[!t]
    \centering
    \includegraphics[width=1\textwidth,keepaspectratio]{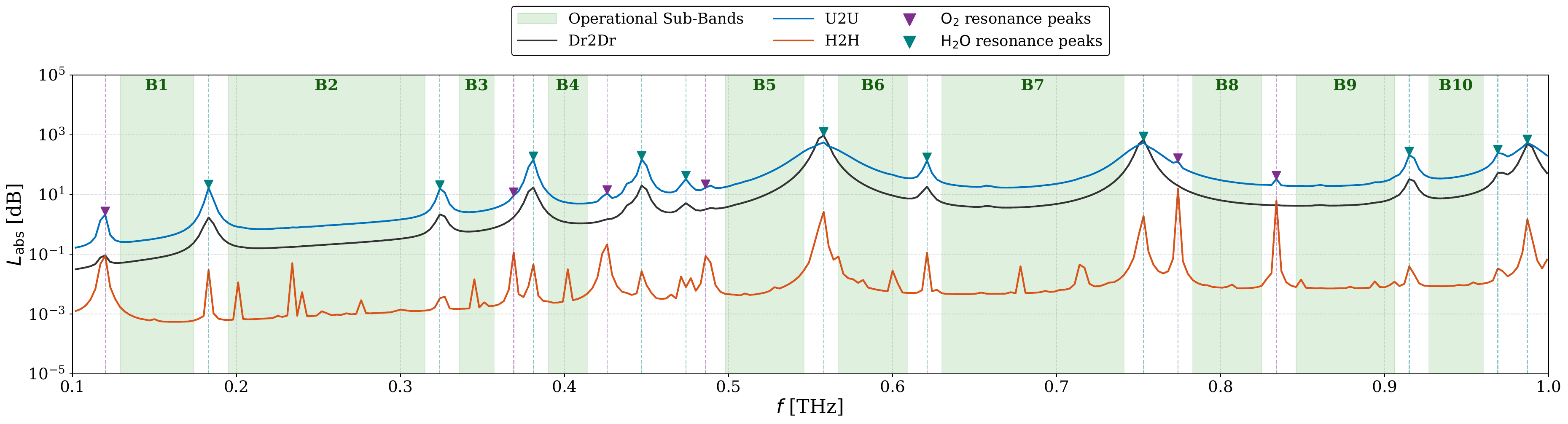}
    \caption{Mean atmospheric absorption loss across $0.1$--$1.0$~THz for the generated Dr2Dr, U2U, and H2H datasets, averaged across all input parameters, alongside the $\mathrm{O_2}$ and dominant $\mathrm{H_2O}$ resonance peaks and the resulting ten OBs (B1--B10).}
    \label{fig:operational_bands_spectrum}
\end{figure*}

\section{Numerical Results and Discussion}
\label{sec:results}

This section presents the multi-profile THz dataset generated in this work, covering four atmospheric profiles and three aerial communication scenarios. It also evaluates the proposed models across atmospheric profiles, communication scenarios, and frequency bands within the 0.1--1.0~THz range. The proposed models are compared to the regression-based models in~\cite{jorjani2026}, along with FSPL serving as an additional reference.

\subsection{Multi-Profile THz Dataset Generation}
\label{subsec:dataset_generation}

\begin{table}[!t]
\caption{Spatial Grid Parameters of Communication Scenarios}
\label{tab:scenarios_and_splits}
\centering
\footnotesize
\renewcommand{\arraystretch}{1.15}
\setlength{\tabcolsep}{3pt}
\begin{tabular}{@{}lccc@{}}
\toprule
\textbf{Scenario} &
\textbf{\shortstack{Altitude Range \\ ($\boldsymbol{z}$) [km]}} &
\textbf{\shortstack{Distance Range \\ ($\boldsymbol{l}$) [km]}} &
\textbf{\shortstack{Spatial Grid\\($\boldsymbol{N_z} \times \boldsymbol{N_l} \times \boldsymbol{N_\theta}$)}} \\
\midrule
\textbf{Dr2Dr} & $0.0$--$0.5$  & $0.01$--$0.1$ & $51 \times 10 \times 21$ \\
\textbf{U2U}   & $0.5$--$20.0$ & $0.5$--$10.0$ & $40 \times 20 \times 21$ \\
\textbf{H2H}   & $20.0$--$30.0$ & $0.5$--$50.0$ & $21 \times 100 \times 21$ \\
\bottomrule
\multicolumn{4}{@{}p{\dimexpr\columnwidth-2\tabcolsep\relax}@{}}{
\scriptsize Altitude and distance are sampled at uniform intervals of $0.01$~km for Dr2Dr and $0.5$~km for U2U and H2H. The zenith angle $\theta \in [0^\circ,90^\circ]$ is sampled uniformly at $N_\theta=21$ points.
}
\end{tabular}
\end{table}

We generate THz channel data across $0.1$--$1.0$~THz using the \texttt{am} tool~\cite{paine2024am}, where atmospheric environments are defined via layered specification (\texttt{.amc}) files. Four standardized profiles are considered: Tropical, Arctic Winter, U.S. Standard Atmosphere 1976, and Midlatitude Summer. In each profile, every layer specifies base pressure, temperature, and gas concentrations, primarily $\mathrm{O_2}$ and $\mathrm{H_2O}$; for instance, Tropical has nearly an order of magnitude more moisture than Arctic Winter, causing higher lower-tropospheric absorption. Each profile is encoded as a 4-dimensional one-hot vector $\mathbf{p}$.
In NTN classifications~\cite{azari2022ntn}, airborne platforms comprise HAPSs around $20$~km and lower-altitude UAVs. To capture distinct lower- and middle-altitude propagation conditions, we split UAV links into two tiers, yielding three scenarios (Dr2Dr, U2U, and H2H) summarized in Table~\ref{tab:scenarios_and_splits}. Although HAPS airspace spans $20$--$50$~km~\cite{abbasi2023haps}, sensitivity analysis across all four profiles shows that above $30$~km, worst-case OB molecular absorption falls below $0.05$~dB ($<0.05\%$ of $L_{\mathrm{FSPL}}$), so propagation reduces directly to FSPL. For each scenario, $z$ and $l$ follow the grids in Table~\ref{tab:scenarios_and_splits}, $\theta \in [0^\circ, 90^\circ]$ is uniformly sampled at $N_\theta = 21$ points, and \texttt{am} computes total path loss over $0.1$--$1.0$~THz at $3.0$~GHz intervals.

Each of the 12 profile--scenario combinations is randomly downsampled to the minimum number of valid samples to prevent scenarios with more samples from dominating training. The balanced data are then divided into disjoint $80\%$ training and $20\%$ test subsets at the $(z, l, \theta, f)$ sample level, ensuring identical splits across all models. For PA-MoE, the $80\%$ training subset is further partitioned randomly into a disjoint $90\%$ expert-training subset and a $10\%$ gate-training subset. Since the dataset is generated by a deterministic radiative transfer solver rather than noisy measurements, evaluating on unseen grid points directly reflects the intended fast approximation of the underlying model, while also retaining enough distance samples $l$ per $(z, \theta, f)$ slice for Stage~1 regression fitting.

\begin{table}[!t]
\caption{Operational and Uniform Frequency Sub-Bands for Evaluation}
\label{tab:frequency_subbands}
\centering
\scriptsize
\renewcommand{\arraystretch}{0.95}
\setlength{\tabcolsep}{2.8pt}
\begin{tabular}{cc@{\hspace{0.5cm}}cc}
\toprule
\multicolumn{2}{c}{\textbf{Operational Bands}} & \multicolumn{2}{c}{\textbf{Uniform Sub-Bands}} \\
\cmidrule(r){1-2}\cmidrule(l){3-4}
\textbf{Sub-Band} & \textbf{Frequency Range [THz]} & \textbf{Sub-Band} & \textbf{Frequency Range [THz]} \\
\midrule
B1  & 0.129--0.174 & U1  & 0.100--0.190 \\
B2  & 0.195--0.315 & U2  & 0.190--0.280 \\
B3  & 0.336--0.357 & U3  & 0.280--0.370 \\
B4  & 0.390--0.414 & U4  & 0.370--0.460 \\
B5  & 0.498--0.546 & U5  & 0.460--0.550 \\
B6  & 0.567--0.609 & U6  & 0.550--0.640 \\
B7  & 0.630--0.741 & U7  & 0.640--0.730 \\
B8  & 0.783--0.825 & U8  & 0.730--0.820 \\
B9  & 0.846--0.906 & U9  & 0.820--0.910 \\
B10 & 0.927--0.960 & U10 & 0.910--1.000 \\
\bottomrule
\end{tabular}
\end{table}

The OBs are the smoother, low-absorption transmission windows between molecular resonance peaks, whereas the PRs comprise the remaining intervals containing the sharp peaks. These ranges are determined from the molecular absorption line tables in Recommendation ITU-R P.676-12~\cite{itu676} over $0.1$--$1.0$~THz. Specifically, we select all $\mathrm{O_2}$ and dominant $\mathrm{H_2O}$ resonance peaks with a line-strength coefficient above one; because $\mathrm{H_2O}$ line strength is proportional to this coefficient, weaker lines (below one) produce negligible absorption relative to background attenuation. Excluding a uniform $9.0$~GHz guard margin around each selected peak and keeping the remaining sufficiently wide windows yields ten OBs (B1--B10), while the remaining intervals containing the selected peaks form the PRs. We also consider an alternative partition into ten uniform $0.09$~THz sub-bands (U1--U10) to evaluate sub-band-fitted regression models across the full spectrum containing PRs; the frequency ranges of both partitions are listed in Table~\ref{tab:frequency_subbands}. 

Fig.~\ref{fig:operational_bands_spectrum} shows the absorption loss from our dataset averaged across all input parameters per scenario. Although generated independently with \texttt{am}, its absorption peaks align closely with the ITU-R $\mathrm{O_2}$ and dominant $\mathrm{H_2O}$ resonances, placing the ten OBs cleanly within the lower-loss transmission windows.
\begin{figure*}[!t]
    \centering
    \subfloat[Dr2Dr]{\includegraphics[width=0.328\textwidth,keepaspectratio]{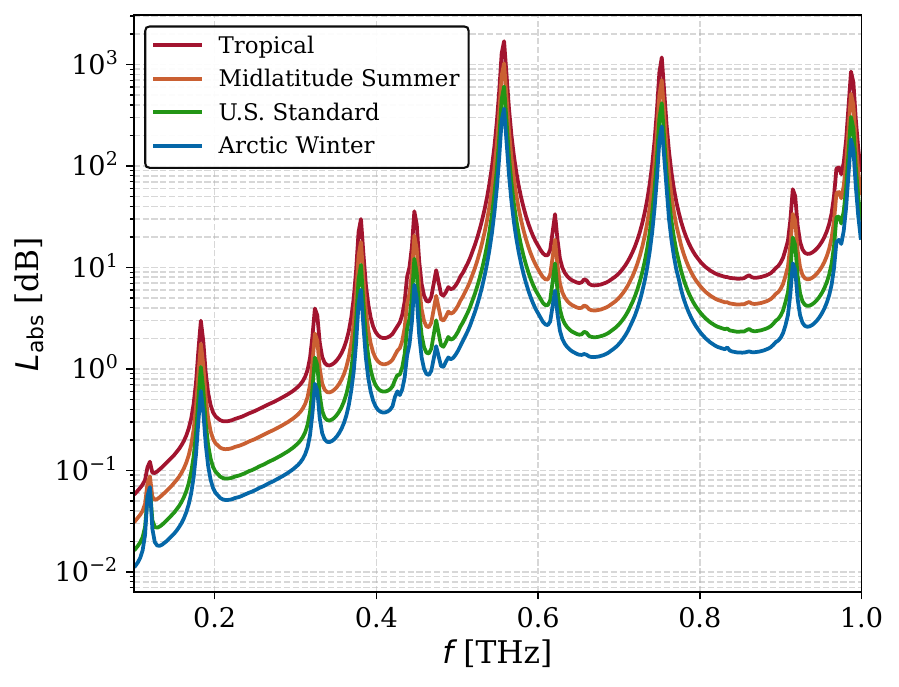}%
    \label{fig:spectra_dr2dr}}
    \hfil
    \subfloat[U2U]{\includegraphics[width=0.328\textwidth,keepaspectratio]{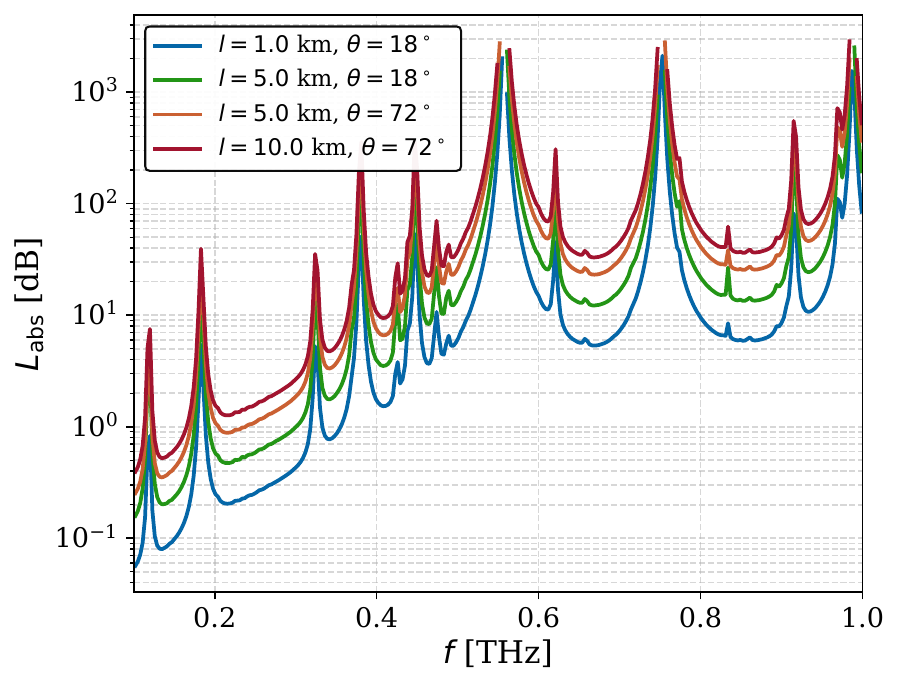}%
    \label{fig:spectra_u2u}}
    \hfil
    \subfloat[H2H]{\includegraphics[width=0.328\textwidth,keepaspectratio]{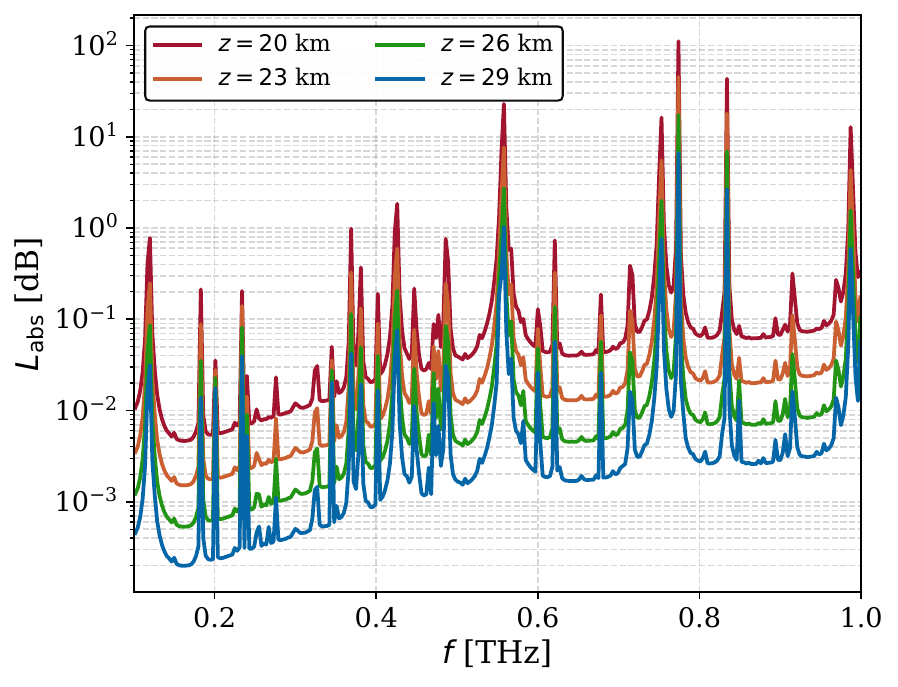}%
    \label{fig:spectra_h2h}}
    \caption{Atmospheric absorption loss across $0.1$--$1.0$~THz under representative link conditions: (a) Dr2Dr across the four atmospheric profiles at $z = 0.20$~km, $l = 0.05$~km, and $\theta = 45^\circ$; (b) U2U across link distances $l \in \{1.0, 5.0, 10.0\}$~km and zenith angles $\theta \in \{18^\circ, 72^\circ\}$ under the U.S. Standard profile at $z = 3.0$~km; and (c) H2H across altitudes $z \in \{20, 23, 26, 29\}$~km under the Tropical profile at $l = 30.0$~km and $\theta = 90^\circ$.}
    \label{fig:absorption_spectra_analysis}
\end{figure*}
Fig.~\ref{fig:absorption_spectra_analysis} illustrates the effect of different link and atmospheric parameters on the absorption loss across the three scenarios. As seen in Figs.~\ref{fig:operational_bands_spectrum} and~\ref{fig:absorption_spectra_analysis}, U2U and Dr2Dr experience much higher absorption losses due to longer link distances and high near-ground moisture, respectively, whereas H2H has much lower loss in the thin, dry air above $20$~km. Specifically, Fig.~\ref{fig:absorption_spectra_analysis}(a) shows that moving from cold, dry Arctic Winter to warm, humid Tropical conditions in Dr2Dr significantly increases absorption across the entire band. In U2U, Fig.~\ref{fig:absorption_spectra_analysis}(b) shows that increasing $l$ directly increases absorption, while increasing $\theta$ toward a horizontal path keeps the signal in lower, denser air layers and yields higher loss. Finally, Fig.~\ref{fig:absorption_spectra_analysis}(c) shows that in H2H, increasing $z$ reduces absorption across the frequency range and narrows the peaks as air pressure decreases; moreover, absorption is already very small across most of the band except at a few sharp resonance peaks, aligning with our earlier observation that OB path loss above $30$~km can be modeled directly using FSPL.

\subsection{Performance Evaluation}
\label{subsec:perf_eval}

We evaluate the prediction accuracy of the considered models on the test set over the aforementioned four atmospheric profiles and three communication scenarios. Accuracy is measured using NRMSE:
\begin{equation}
\mathrm{NRMSE}
=\frac{\mathrm{RMSE}_{\mathrm{dB}}}{\bar{L}_{\mathrm{total}}}
=\frac{
\sqrt{\frac{1}{N_{\mathrm{eval}}}
\sum_{i=1}^{N_{\mathrm{eval}}}
(L_{\mathrm{total},i}-\hat{L}_i)^2}
}{
\frac{1}{N_{\mathrm{eval}}}
\sum_{i=1}^{N_{\mathrm{eval}}}L_{\mathrm{total},i}
},
\label{eq:nrmse}
\end{equation}
where $\mathrm{RMSE}_{\mathrm{dB}}$ and $\bar{L}_{\mathrm{total}}$ are the prediction root mean square error and reference sample mean of total path loss in dB, respectively, and $N_{\mathrm{eval}}$ is the number of evaluated test links. Because total path loss varies vastly between short-range links and severe atmospheric absorption peaks, NRMSE normalizes the error by each evaluation set's mean path loss.

\begin{table}[!t]
\caption{Model Configurations and Training Hyperparameters}
\label{tab:hyperparams}
\centering
\footnotesize
\renewcommand{\arraystretch}{1.15}
\setlength{\tabcolsep}{4pt}
\setlength{\aboverulesep}{0pt}
\setlength{\belowrulesep}{0pt}
\begin{tabularx}{\columnwidth}{@{}Xl@{}}
\toprule
\textbf{Parameter} & \textbf{Value} \\
\midrule
Polynomial degree ($P$) & $6$ \\
\lightline
Fourier frequencies ($N_{\mathrm{FF}}$) & $16$ \\
\lightline
Fourier initialization std. ($\sigma_\omega$) & $10\pi$ \\
\lightline
PARN input dimension ($d_{\mathrm{in}}$) & $41$ \\
\lightline
Gate input dimensions (OB / PR) & $44$ / $47$ \\
\lightline
Hidden dimension ($d_h,\,d_g$) & $128$ \\
\lightline
Residual blocks ($K$) & $3$ \\
\lightline
Training epochs ($T$, PARN / PA-MoE) & $300$ / $150$ \\
\lightline
Initial learning rate ($\eta_0$, PARN / PA-MoE) & $10^{-3}$ / $5{\times}10^{-4}$ \\
\lightline
Huber threshold ($\delta$) & $0.05$~dB \\
\lightline
High-absorption Huber threshold ($\delta_{\mathrm{HA}}$) & $5.0$~dB \\
\lightline
High-absorption quantile ($q_{\mathrm{HA}}$) & $0.985$ \\
\lightline
High-absorption upweighting ($\lambda_{\mathrm{HA}}$) & $4.0$ \\
\lightline
Relative error weight ($\gamma_{\mathrm{rel}}$) & $5.0$ \\
\lightline
Reference penalty weight ($\gamma_{\mathrm{ref}}$) & $2.0$ \\
\lightline
Optimizer ($\beta_1,\,\beta_2$) & AdamW ($0.9,\,0.999$) \\
\lightline
Weight decay & $10^{-3}$ \\
\lightline
Learning rate schedule & Cosine annealing ($\eta_T = 0$) \\
\lightline
Mini-batch size ($N_{\mathrm{batch}}$) & $8{,}192$ \\
\bottomrule
\end{tabularx}
\end{table}

\subsubsection{Model Configurations and Hyperparameters}
\label{subsubsec:hyperparams}

Table~\ref{tab:hyperparams} summarizes the model configurations and training hyperparameters, selected to keep the models compact and computationally lightweight while maintaining high prediction accuracy. For the 4D cascaded regression model, setting $P=6$ matches the baselines in~\cite{jorjani2026} and captures the curvature of $a_3(f)$ within OBs without higher-order oscillations. In PA-MoE, the three experts inherit the pre-trained PARN backbone, both regional gates adopt the same residual architecture, and the listed training settings apply to each sub-network. To ensure that $\hat{L}_{\mathrm{OB}}^{\mathrm{cand}}$ and $\hat{L}_{\mathrm{PR}}^{\mathrm{cand}}$ in~\eqref{eq:cand_ob} and~\eqref{eq:cand_pr} initially reproduce $\hat{L}_{\mathrm{PARN}}$, the residual experts use zero-initialized output layers ($\mathbf{W}_{\mathrm{out}}^{(\mathrm{OB})}=\mathbf{W}_{\mathrm{out}}^{(\mathrm{PR})}=\mathbf{0}$, $b_{\mathrm{out}}^{(\mathrm{OB})}=b_{\mathrm{out}}^{(\mathrm{PR})}=0$). Similarly, both gates use zero output weights ($\mathbf{W}_{g,\mathrm{out}}^{(\mathrm{OB})}=\mathbf{W}_{g,\mathrm{out}}^{(\mathrm{PR})}=\mathbf{0}$) and initial biases $\mathbf{b}_{g,\mathrm{out}}^{(\mathrm{OB})}=[2.5,0]^{\top}$ and $\mathbf{b}_{g,\mathrm{out}}^{(\mathrm{PR})}=[2.5,0,0]^{\top}$ to initially favor $\hat{L}_{\mathrm{PARN}}$.

\subsubsection{Broadband and Sub-Band Accuracy Evaluation}
\label{subsubsec:spectral_analysis}

\begin{figure*}[!t]
    \centering
    \subfloat[Dr2Dr]{\includegraphics[width=0.328\textwidth,keepaspectratio]{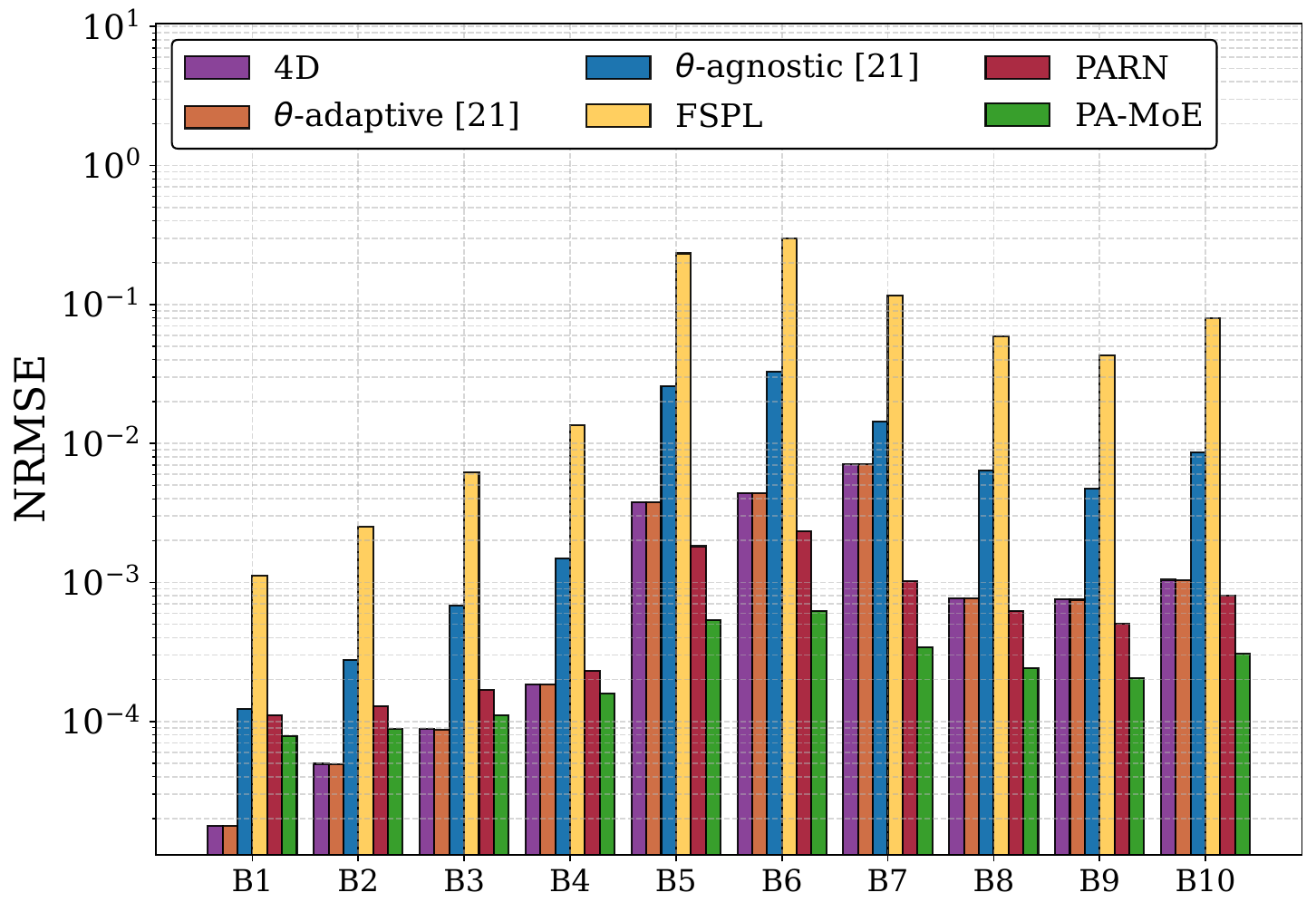}%
    \label{fig:results_ob_dr2dr}}
    \hfil
    \subfloat[U2U]{\includegraphics[width=0.328\textwidth,keepaspectratio]{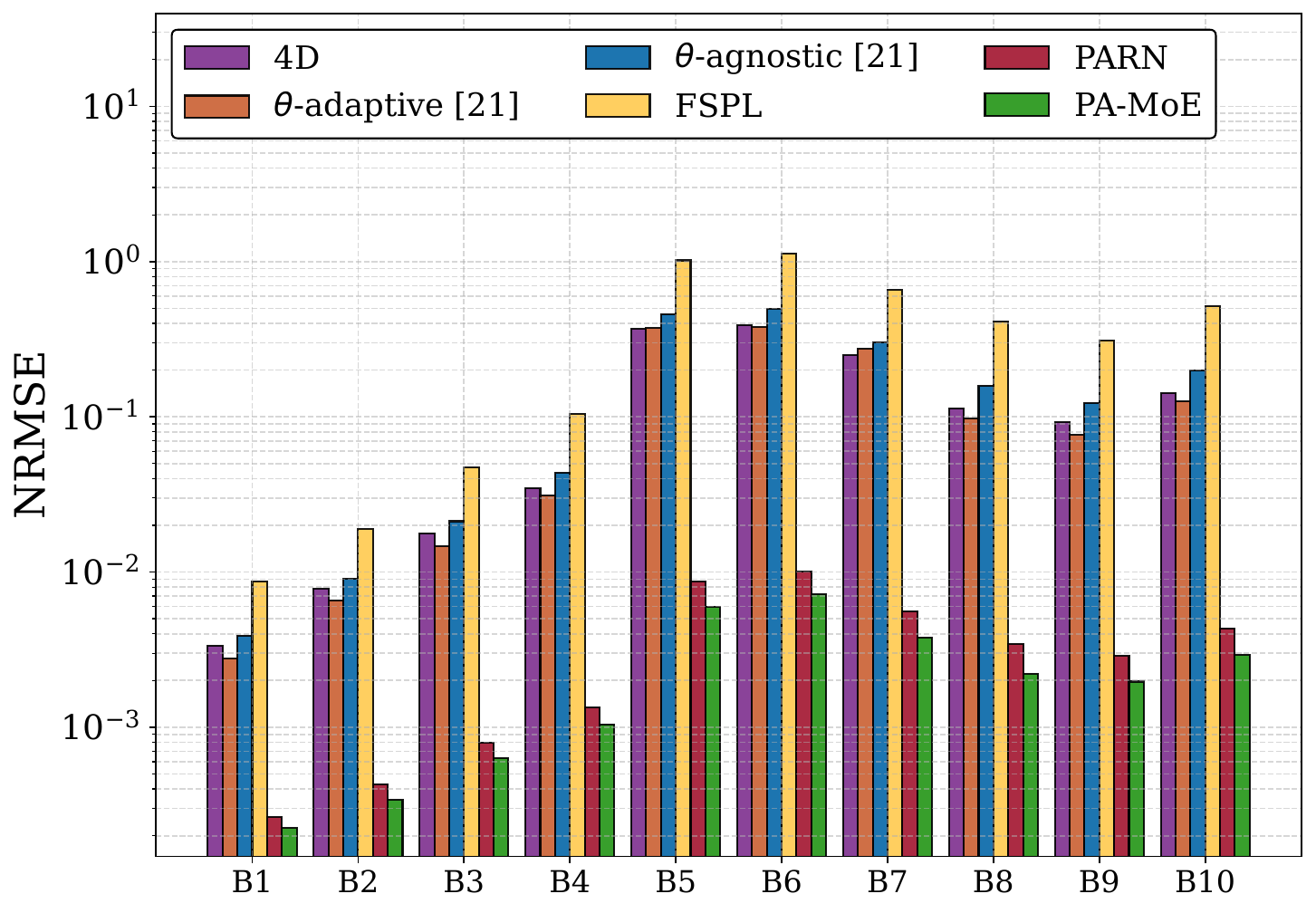}%
    \label{fig:results_ob_u2u}}
    \hfil
    \subfloat[H2H]{\includegraphics[width=0.328\textwidth,keepaspectratio]{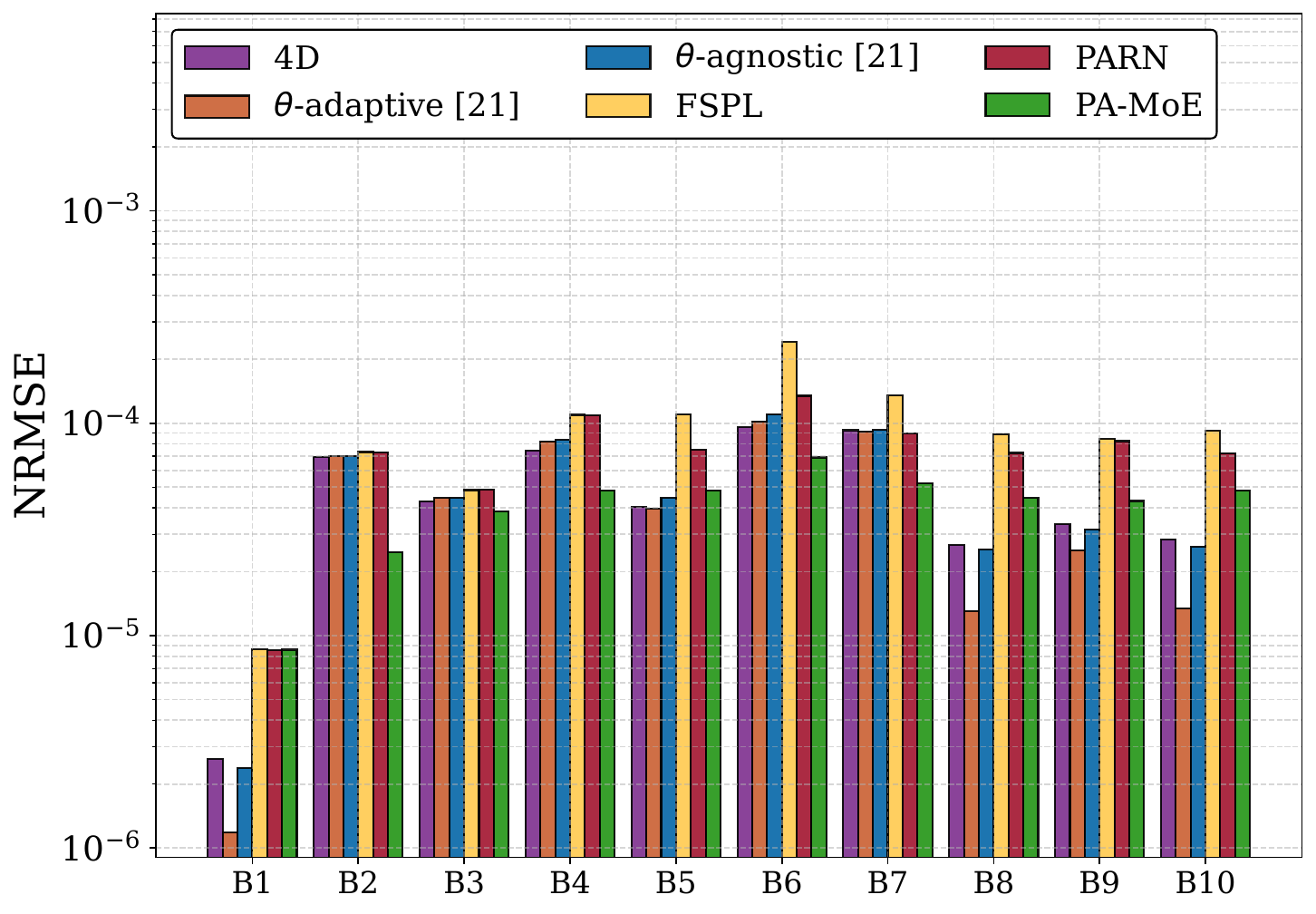}%
    \label{fig:results_ob_haps}}
    \caption{NRMSE across ten OBs for different communication scenarios, averaged over the four atmospheric profiles}
    \label{fig:results_ob_subbands}
\end{figure*}

\begin{figure*}[!t]
    \centering
    \subfloat[Dr2Dr]{\includegraphics[width=0.328\textwidth,keepaspectratio]{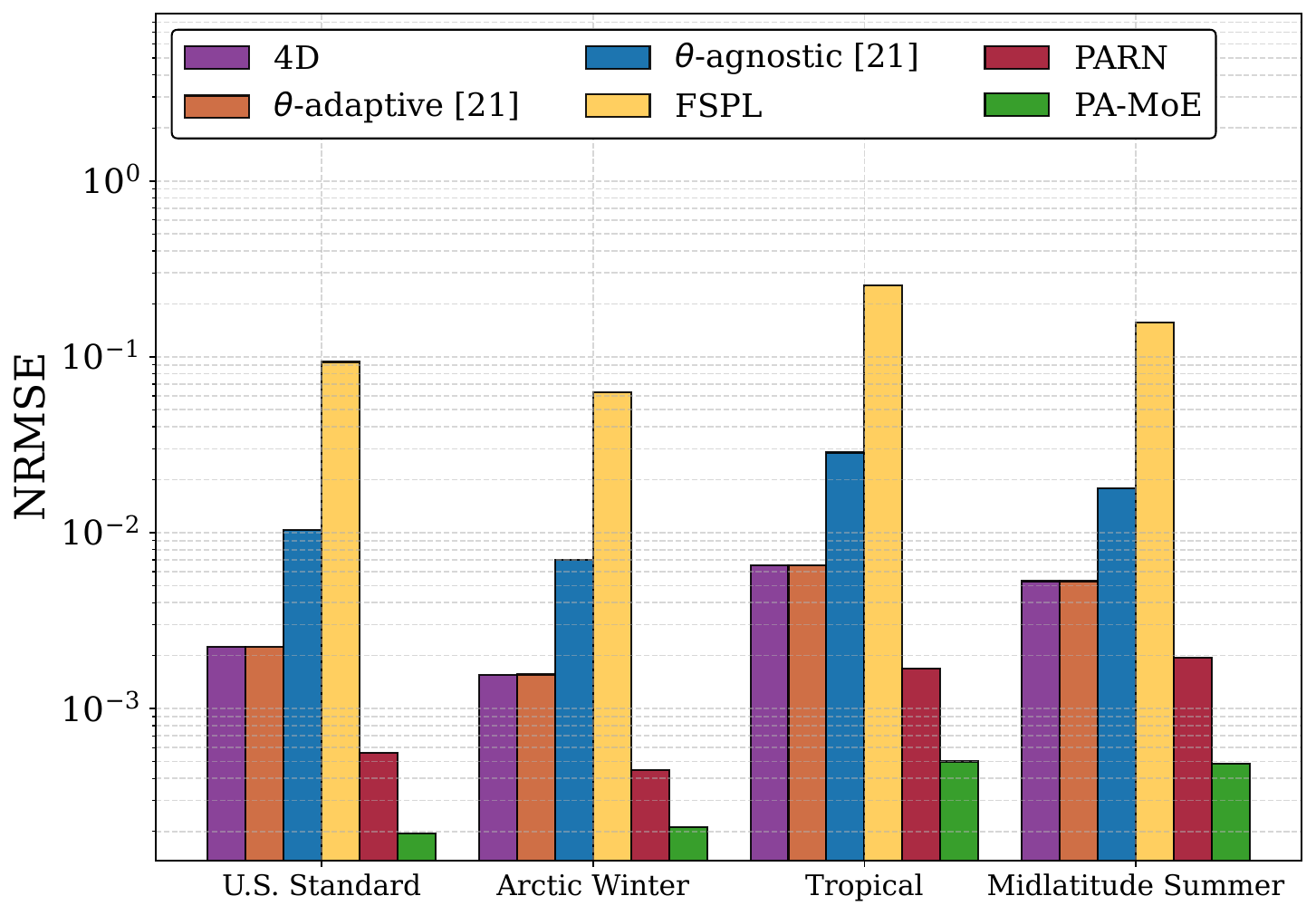}%
    \label{fig:results_ob_prof_dr2dr}}
    \hfil
    \subfloat[U2U]{\includegraphics[width=0.328\textwidth,keepaspectratio]{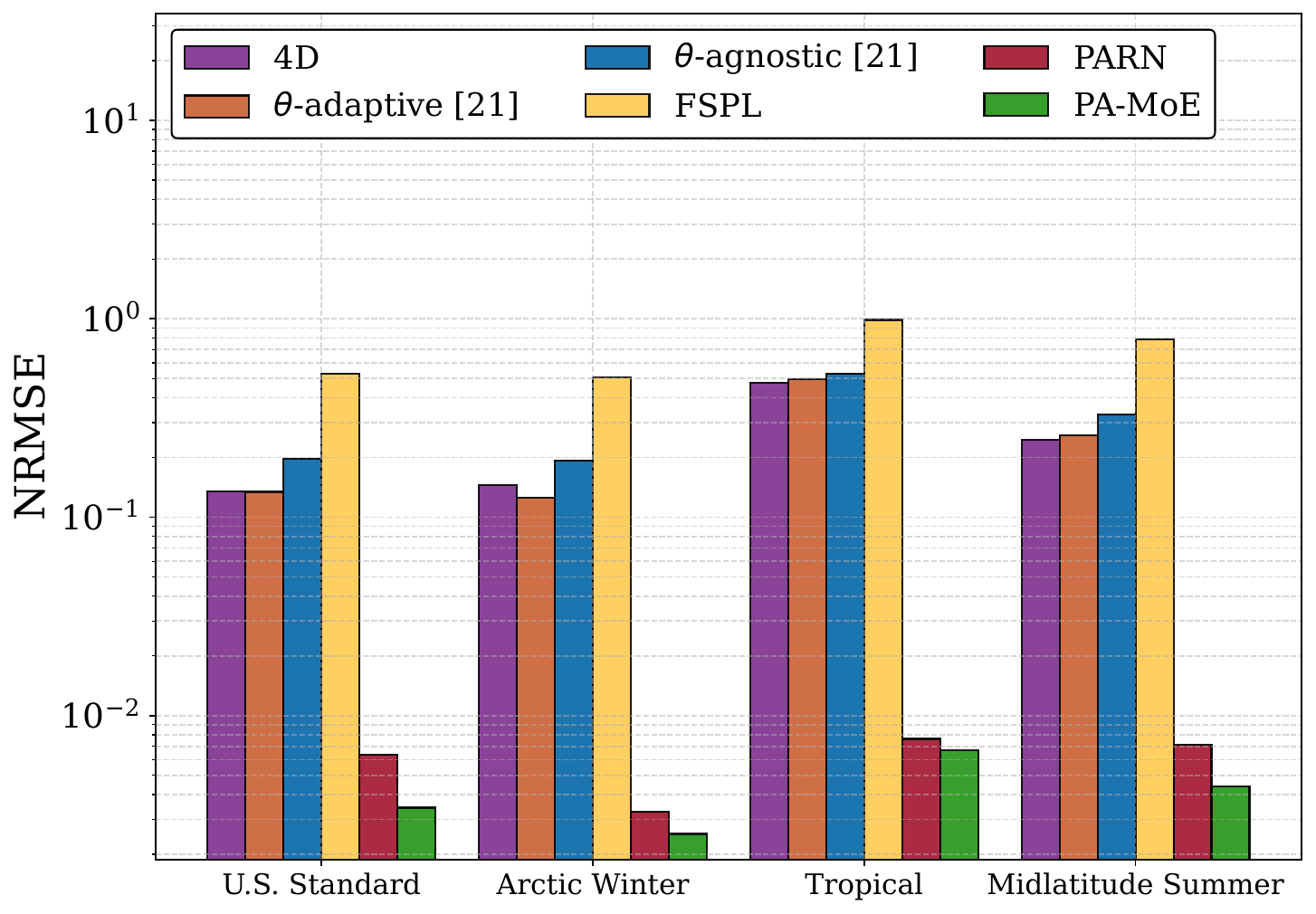}%
    \label{fig:results_ob_prof_u2u}}
    \hfil
    \subfloat[H2H]{\includegraphics[width=0.328\textwidth,keepaspectratio]{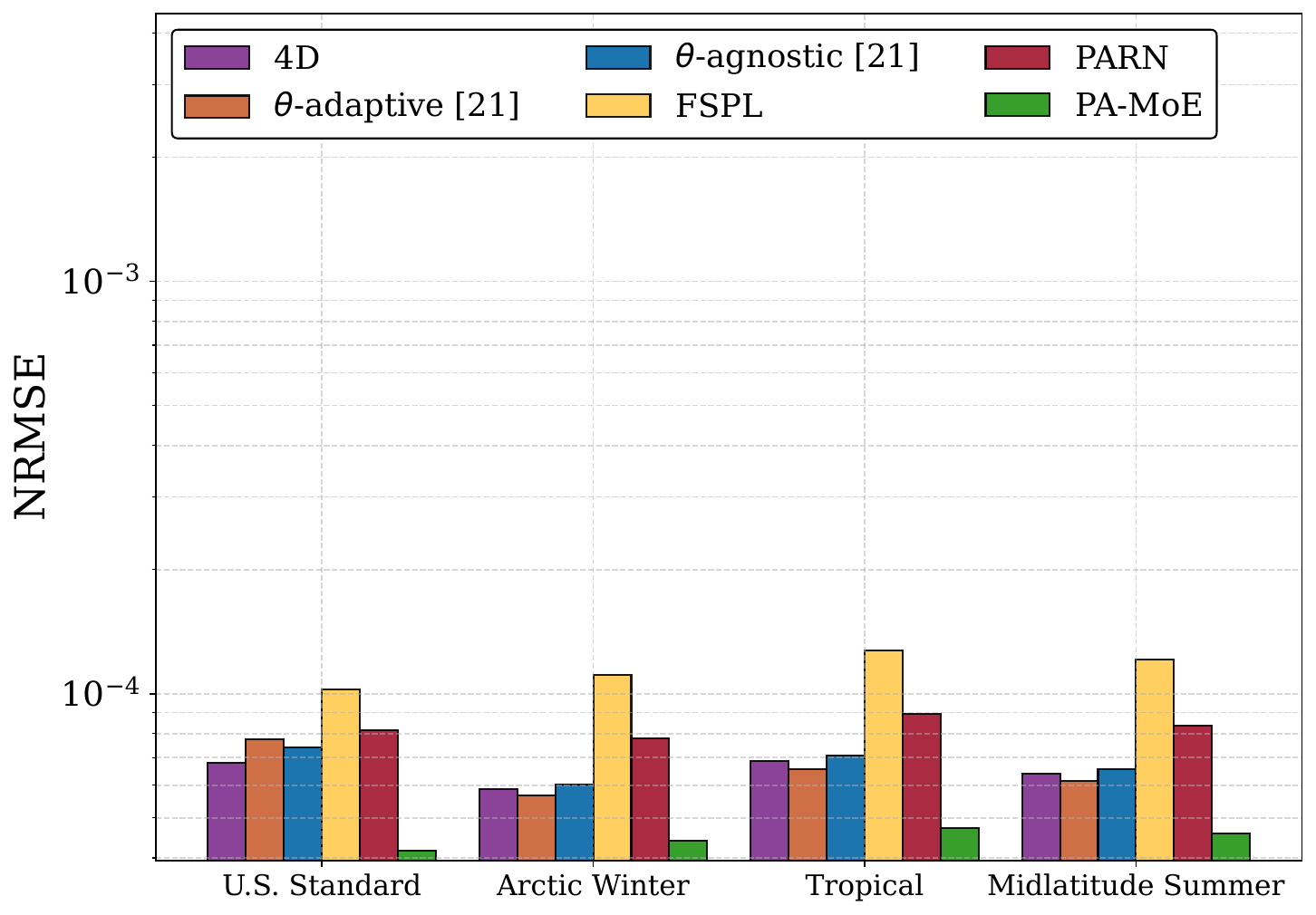}%
    \label{fig:results_ob_prof_haps}}
    \caption{NRMSE across the four atmospheric profiles for different communication scenarios, aggregated across the ten OBs}
    \label{fig:results_ob_profiles}
\end{figure*}

\begin{figure*}[!t]
    \centering
    \subfloat[Dr2Dr]{\includegraphics[width=0.328\textwidth,keepaspectratio]{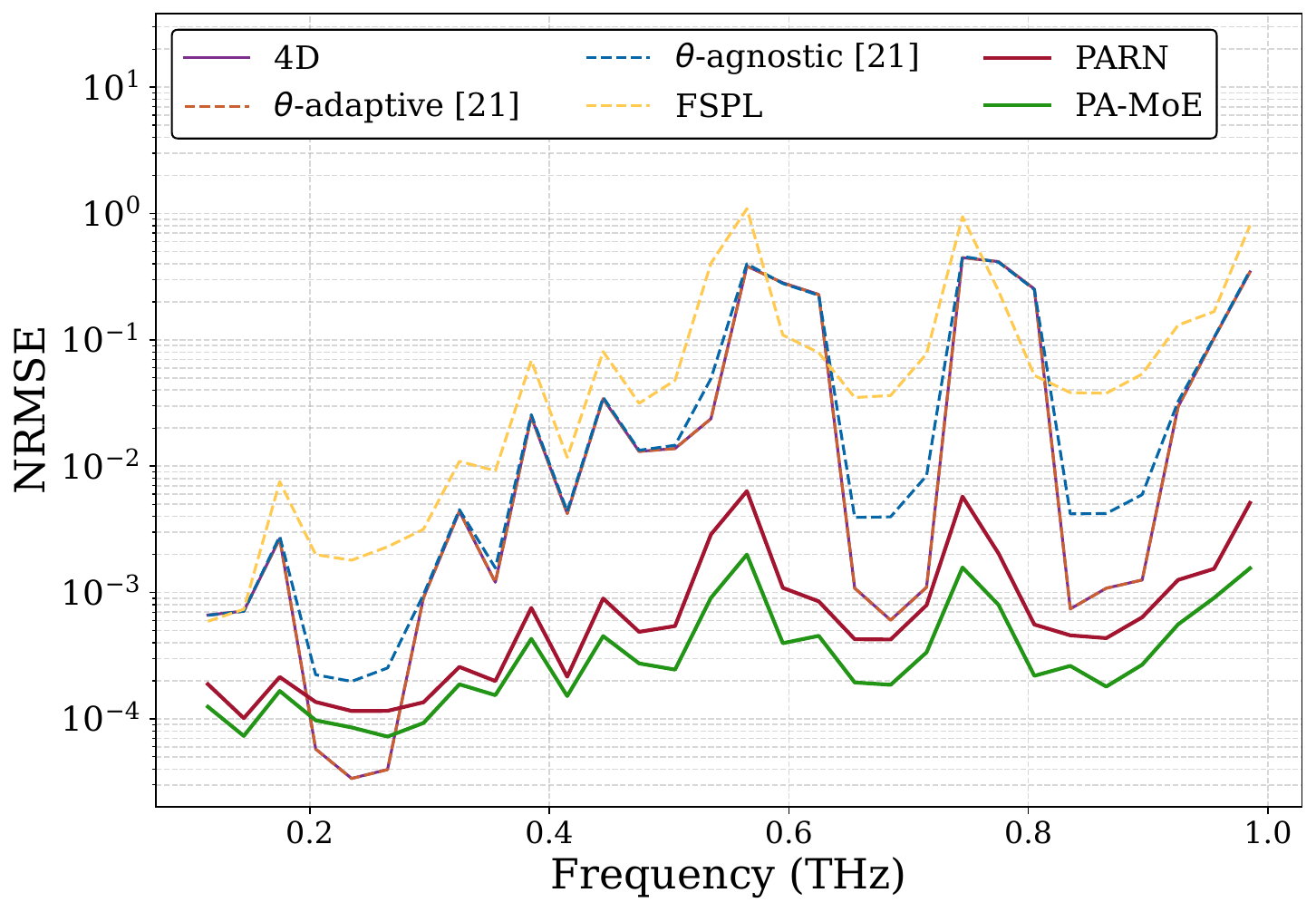}%
    \label{fig:results_spectral_dr2dr}}
    \hfil
    \subfloat[U2U]{\includegraphics[width=0.328\textwidth,keepaspectratio]{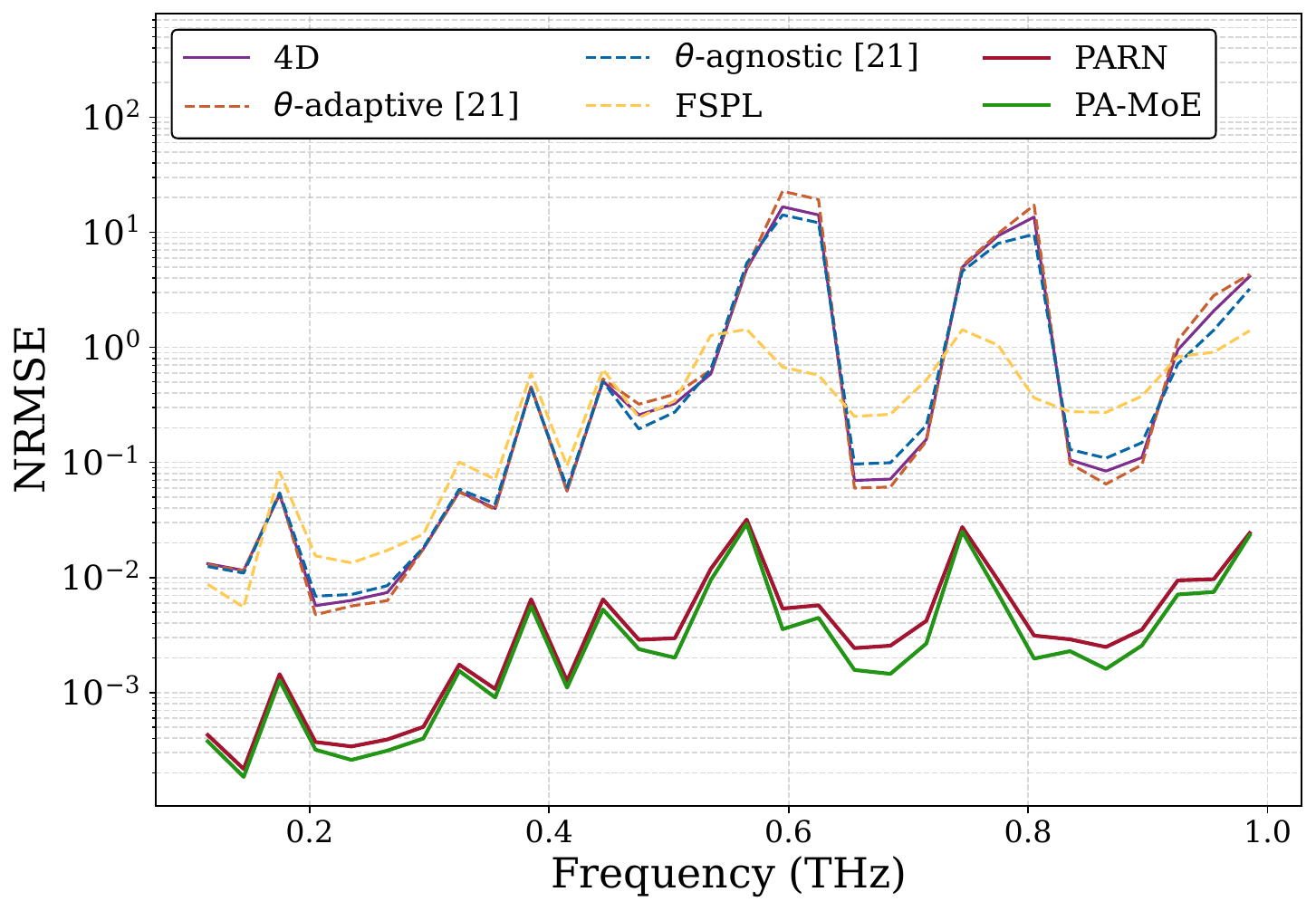}%
    \label{fig:results_spectral_u2u}}
    \hfil
    \subfloat[H2H]{\includegraphics[width=0.328\textwidth,keepaspectratio]{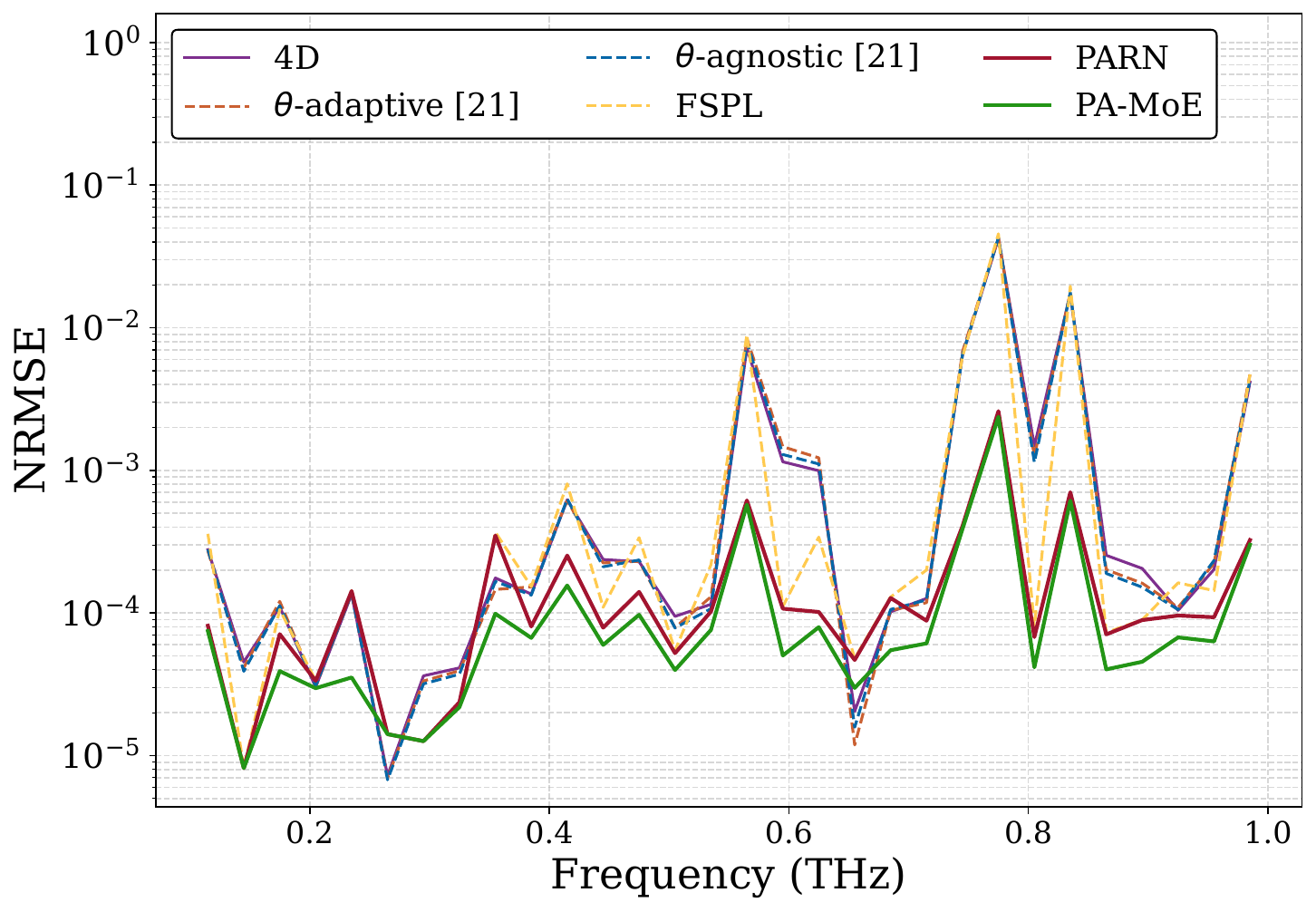}%
    \label{fig:results_spectral_haps}}
    \caption{Frequency-dependent NRMSE across $0.1$--$1.0$~THz, including PRs, for different communication scenarios, averaged over the four atmospheric profiles}
    \label{fig:results_spectral}
\end{figure*}

We evaluate the models across the $3.0$~GHz frequency grid using the two partitions listed in Table~\ref{tab:frequency_subbands}: the ten OBs, which represent low-loss transmission windows, and ten uniform $0.09$~THz sub-bands that cover the entire spectrum. A key distinction in this evaluation is that PARN and PA-MoE each use a single trained model to cover all frequencies, atmospheric profiles, and aerial scenarios. In contrast, in the evaluations shown in Figs.~\ref{fig:results_ob_subbands}--\ref{fig:results_spectral} and Table~\ref{tab:nrmse_summary}, a separate regression model is fitted independently for each combination of communication scenario, atmospheric profile, and sub-band.

Fig.~\ref{fig:results_ob_subbands} evaluates the models on the OBs, averaged across the four atmospheric profiles. Among the regression methods, the proposed 4D cascaded model closely matches the more complex $\theta$-adaptive baseline across all scenarios and outperforms the $\theta$-agnostic model. Despite per-OB regression fitting, the neural models generally achieve better performance, particularly in Dr2Dr and U2U. This advantage is most evident in U2U, where long distances and wide altitude ranges cause strong absorption variations that regression models struggle to approximate. Similarly, in Dr2Dr, the neural models perform well despite high water vapor content and short link distances, which make normalized error harder to minimize. Conversely, in H2H, individual regression models yield lower errors than PARN across most OBs and atmospheric profiles, while PA-MoE maintains the best overall performance. As shown in Figs.~\ref{fig:operational_bands_spectrum} and~\ref{fig:absorption_spectra_analysis}, the thin, dry air above $20$~km yields very low OB absorption, creating smooth, nearly flat attenuation curves that regression models easily approximate. In contrast, as a single network across all scenarios, PARN is influenced by the much larger Dr2Dr and U2U absorption losses and retains a slight residual bias in H2H's near-zero absorption regime. PA-MoE overcomes this via its OB residual expert and OB gate: guided by the relative error and reference penalty terms in $\mathcal{L}_{\mathrm{MoE}}$, it eliminates PARN's local bias to achieve the lowest NRMSE.

Fig.~\ref{fig:results_ob_profiles} aggregates these results across the ten OBs to compare performance across the four atmospheric profiles. Across all weather conditions, the 4D model closely matches the $\theta$-adaptive baseline, while the neural models achieve lower NRMSE than regression in U2U and Dr2Dr by naturally adapting to different atmospheric profiles, with PA-MoE further improving over PARN. Notably, the neural models achieve their highest accuracy in cold, dry Arctic Winter, where minimal water vapor creates smoother, easily predictable absorption, whereas errors slightly increase in warm, humid Tropical conditions, where dense water vapor causes severe, harder-to-fit absorption spikes. 

Fig.~\ref{fig:results_spectral} compares model performance across the full $0.1$--$1.0$~THz spectrum (both OBs and PRs) over $0.03$~THz intervals. The neural models are evaluated as before, while the regression models are fitted per uniform sub-band (U1--U10) to test whether the neural models still outperform them. In Dr2Dr and U2U, all regression models exhibit severe NRMSE spikes around molecular absorption resonances, whereas the neural models maintain lower full-spectrum errors, with PA-MoE consistently achieving the lowest NRMSE across both OBs and PRs. In H2H, thin air lowers overall NRMSE and keeps regression models competitive within OBs; however, their errors still jump sharply at narrow resonance peaks, where PARN and especially PA-MoE reduce peak errors.

Table~\ref{tab:nrmse_summary} summarizes Figs.~\ref{fig:results_ob_subbands}--\ref{fig:results_spectral}, reporting the test NRMSE computed per profile across the ten OBs and the full $0.1$--$1.0$~THz spectrum, then averaged over the four profiles. Within OBs, consistent with Figs.~\ref{fig:results_ob_subbands} and~\ref{fig:results_ob_profiles}, the 4D model closely matches the $\theta$-adaptive across all scenarios and outperforms the $\theta$-agnostic in Dr2Dr. Despite per-OB fitting, PARN reduces OB NRMSE below regression in Dr2Dr and by over an order of magnitude in U2U. PA-MoE achieves the lowest error in all scenarios, reducing OB NRMSE by over an order of magnitude below all regression baselines in Dr2Dr and U2U and outperforming PARN and regression in H2H. Reflecting the resonance spikes in Fig.~\ref{fig:results_spectral}, including PRs raises full-band regression NRMSE by roughly two orders of magnitude in Dr2Dr and H2H, and to above $5$ in U2U. In contrast, both neural models maintain low full-spectrum errors: relative to regression, PARN reduces full-band NRMSE by over one order of magnitude in H2H, nearly two in Dr2Dr, and over two in U2U, while PA-MoE improves further across all scenarios (over one order in H2H and over two in Dr2Dr and U2U).

\begin{table*}[!t]
\caption{NRMSE Across Operational Bands and the Full $0.1$--$1.0$~THz Spectrum}
\label{tab:nrmse_summary}
\centering
\footnotesize
\renewcommand{\arraystretch}{1.15}
\setlength{\tabcolsep}{4pt}
\resizebox{\textwidth}{!}{%
\begin{tabular}{@{}l ccccc ccccc@{}}
\toprule
\multirow{2}{*}{\textbf{Scenario}} &
\multicolumn{5}{c}{\textbf{Operational Bands (OBs)}} &
\multicolumn{5}{c}{\textbf{Full Band}} \\
\cmidrule(lr){2-6} \cmidrule(l){7-11}
& $\boldsymbol{\theta}$\textbf{-Adaptive}~\cite{jorjani2026}
& $\boldsymbol{\theta}$\textbf{-Agnostic}~\cite{jorjani2026}
& \textbf{4D}
& \textbf{PARN}
& \textbf{PA-MoE}
& $\boldsymbol{\theta}$\textbf{-Adaptive}~\cite{jorjani2026}
& $\boldsymbol{\theta}$\textbf{-Agnostic}~\cite{jorjani2026}
& \textbf{4D}
& \textbf{PARN}
& \textbf{PA-MoE} \\
\midrule
\textbf{Dr2Dr}
& $3.91{\times}10^{-3}$ & $1.60{\times}10^{-2}$ & $3.90{\times}10^{-3}$ & $1.16{\times}10^{-3}$ & $3.48{\times}10^{-4}$
& $3.21{\times}10^{-1}$ & $3.30{\times}10^{-1}$ & $3.20{\times}10^{-1}$ & $4.63{\times}10^{-3}$ & $1.39{\times}10^{-3}$ \\

\textbf{U2U}
& $2.54{\times}10^{-1}$ & $3.12{\times}10^{-1}$ & $2.51{\times}10^{-1}$ & $6.09{\times}10^{-3}$ & $4.26{\times}10^{-3}$
& $7.92$ & $5.49$ & $6.36$ & $1.89{\times}10^{-2}$ & $1.74{\times}10^{-2}$ \\

\textbf{H2H}
& $6.53{\times}10^{-5}$ & $6.78{\times}10^{-5}$ & $6.50{\times}10^{-5}$ & $8.33{\times}10^{-5}$ & $4.48{\times}10^{-5}$
& $9.00{\times}10^{-3}$ & $8.98{\times}10^{-3}$ & $8.84{\times}10^{-3}$ & $5.42{\times}10^{-4}$ & $4.89{\times}10^{-4}$ \\
\bottomrule
\end{tabular}%
}
\end{table*}

\section{Computational Complexity and Latency}
\label{sec:complexity}

\begin{table*}[!t]
\centering
\footnotesize
\setlength{\tabcolsep}{4pt}
\caption{Computational Complexity and Inference Latency Comparison}
\label{tab:complexity}

\resizebox{\textwidth}{!}{%
\begin{tabular}{@{}l c c c c r r r r@{}}
\toprule
\textbf{Modeling} &
\textbf{No. of} &
\textbf{Parameters /} &
\textbf{Total} &
\textbf{FLOPs /} &
\multicolumn{2}{c}{\textbf{CPU Latency}} &
\multicolumn{2}{c}{\textbf{GPU Latency}} \\
\cmidrule(lr){6-7} \cmidrule(lr){8-9}
\textbf{Method} & \textbf{Models} &
\textbf{Model} &
\textbf{Parameters} &
\textbf{Prediction} &
\textbf{Single ($\boldsymbol{\mu}$s)} &
\textbf{Batch (ms)} &
\textbf{Single ($\boldsymbol{\mu}$s)} &
\textbf{Batch (ms)} \\
\midrule

$\theta$-Adaptive \cite{jorjani2026}
& 2,520 & 8 & 20,160 & 25
& $240.44 \pm 16.91$
& $2.995 \pm 0.284$
& $1{,}043.99 \pm 75.87$
& $0.838 \pm 0.046$ \\

$\theta$-Agnostic \cite{jorjani2026}
& 120 & 16 & 1,920 & 45
& $283.70 \pm 22.18$
& $1.848 \pm 0.136$
& $1{,}123.11 \pm 221.01$
& $0.967 \pm 0.044$ \\

4D
& 120 & 9 & 1,080 & 25
& $182.43 \pm 13.11$
& $1.381 \pm 0.077$
& $607.22 \pm 34.83$
& $0.653 \pm 0.033$ \\

PARN
& 1 & 105,361 & 105,361 & 210,895
& $420.67 \pm 70.12$
& $38.435 \pm 1.530$
& $899.82 \pm 48.14$
& $1.956 \pm 0.148$ \\

PA-MoE
& 1 & 633,673 & 633,673
& {\scriptsize 633,735 (OB) / 845,662 (PR)$^{\dagger}$}
& $1{,}844.12 \pm 134.89$
& $138.272 \pm 21.533$
& $4{,}721.43 \pm 220.43$
& $6.811 \pm 0.310$ \\

\bottomrule
\multicolumn{9}{p{0.99\linewidth}}{%
\vspace{0.5mm}\scriptsize
\textit{Note:} Batch latency represents execution time for 8,192 dynamic links (100 trials, 25 warm-up, 5th--95th percentile filtered).
$^{\dagger}$Reflects frequency-routed evaluation range: 633,735 FLOPs (316,580 active parameters) in OBs to 845,662 FLOPs (422,454 active parameters) in PRs. Unrouted full-pass evaluation across all experts and gates requires 1,268,482 FLOPs.
}
\end{tabular}%
}
\end{table*}

This section compares the computational cost of the regression-based and neural models. We first analyze their asymptotic inference complexity and then examine the parameter count of each model, followed by the estimated floating-point operation (FLOP) counts per prediction and empirical inference latency on CPU and GPU hardware for both single-link and batch evaluations. Because regression fitting and network training are one-time offline processes, our analysis focuses exclusively on inference cost. Fast inference is essential in dynamic aerial networks where path loss must be evaluated repeatedly across large numbers of candidate links, a process that can otherwise require hundreds of milliseconds per link when using line-by-line radiative transfer tools such as \texttt{am}~\cite{paine2024am}.

\subsection{Theoretical Complexity Analysis}
The 4D cascaded model computes path loss directly from a closed-form expression whose evaluation cost scales with the frequency-polynomial degree $P$ as $\mathcal{C}_{\mathrm{4D}} = \mathcal{O}(P)$.
PARN's inference cost is dominated by the input projection, which maps the $d_{\mathrm{in}}$-dimensional input to the $d_h$-dimensional hidden representation, and the dense transformations within its $K$ residual blocks. Thus, $\mathcal{C}_{\mathrm{PARN}} =\mathcal{O}(d_{\mathrm{in}}d_h+Kd_h^2)$. PA-MoE adds specialized experts and regional gates to PARN. Spectral pre-routing activates the PARN backbone, one or two specialized experts, and one regional gate, rather than evaluating all experts. Since these counts are fixed and $d_g = d_h$, the asymptotic inference complexity of PA-MoE is $\mathcal{C}_{\mathrm{PA\text{-}MoE}} =\mathcal{O}(d_{\mathrm{in}}d_h+Kd_h^2)$. However, evaluating multiple experts and the corresponding gate increases its constant computational cost relative to PARN. Unlike inference cost, parameter storage must account for all experts and gates, including those inactive for a given input.

\subsection{Parameter Counts, FLOPs, and Inference Latency}

Although asymptotic notation provides a theoretical view of computational scaling, it does not fully capture the actual memory requirements and hardware-dependent factors that affect practical performance. To provide a more realistic assessment of computational efficiency, Table~\ref{tab:complexity} reports the parameter counts, FLOPs per prediction, and measured inference latencies across all evaluated models. In terms of parameter counts, the regression models require fewer total parameters ($1{,}080$--$20{,}160$) than the neural models, with the 4D model being the most compact, though they require $120$--$2{,}520$ separate models across conditions and sub-bands. In contrast, PARN ($105{,}361$ parameters) and PA-MoE ($633{,}673$ parameters) each cover all conditions with a single model. PA-MoE has the largest parameter count because it stores multiple expert networks and regional gates alongside the PARN backbone.

The per-link FLOP counts reported in Table~\ref{tab:complexity} are obtained using a symbolic operator tracer that counts the elementary FLOPs required for one path loss prediction. The FLOP count represents the number of arithmetic operations that a model performs during a single prediction. The operations are grouped into three categories: (i) standard arithmetic operations (addition, subtraction, multiplication, and division); (ii) transcendental functions (exponential, logarithmic, and trigonometric functions), which generally require more computation than standard arithmetic; and (iii) comparison and clamping operations (logical operations and bounds, including absolute-value and non-negative clamping). The reported operation count sums the counted operations across these three categories for each path loss prediction. As shown in Table~\ref{tab:complexity}, the 4D cascaded and $\theta$-adaptive models have the lowest computational cost, followed closely by the $\theta$-agnostic model. In contrast, the neural models require much higher per-prediction computation, with PARN requiring $210{,}895$ FLOPs compared with $25$--$45$ FLOPs for the regression models. PA-MoE has the highest computational cost due to its specialized expert networks and regional gates. However, spectral pre-routing reduces this cost by activating only the relevant experts and regional gate for each prediction rather than evaluating the full network, lowering the count from $1{,}268{,}482$ FLOPs to $633{,}735$ FLOPs in OBs and $845{,}662$ FLOPs in PRs.

Inference latency is measured for both single-link requests and batches of $8{,}192$ links---matching the training mini-batch size and representing parallel link evaluations in large-scale network-level simulations. The benchmarks are performed on a dual-core Intel Xeon CPU and an NVIDIA Tesla T4 GPU in Google Colab. For each prediction using the regression models, the corresponding parameter set is selected based on the atmospheric profile, communication scenario, and OB, which introduces lookup and indexing overhead during inference. Each benchmark consists of $100$ trials following $25$ warm-up iterations.

Comparing the single-link evaluations in Table~\ref{tab:complexity}, on the CPU, the 4D cascaded model is the fastest ($182.43$~$\mu$s), followed by the $\theta$-adaptive ($240.44$~$\mu$s) and $\theta$-agnostic ($283.70$~$\mu$s) models. Despite their higher FLOP counts, the neural models' single-link CPU latencies remain low---$420.67$~$\mu$s for PARN and $1{,}844.12$~$\mu$s for PA-MoE under the reported test setup. This is partly because they perform prediction through a single forward pass, without the parameter-selection overhead of the regression models. On the GPU, all models have higher single-link latencies because processing a single sample does not fully utilize GPU parallelism, and the overhead of launching GPU operations becomes more noticeable. Among the neural models, PARN remains relatively fast ($899.82$~$\mu$s), whereas PA-MoE has the longest inference time ($4{,}721.43$~$\mu$s) due to its more complex architecture.
In batch evaluations of $8{,}192$ links, the differences in computational efficiency across the models and hardware platforms become more apparent. On the CPU, the 4D cascaded model achieves the lowest batch latency, followed by the $\theta$-agnostic and $\theta$-adaptive models. PARN and PA-MoE require longer execution times due to their more computationally demanding neural architectures. On the GPU, parallel processing substantially reduces the inference time of the neural models. Notably, PARN achieves a batch latency close to that of the regression models, while providing broadband predictions across all considered conditions through a single model. PA-MoE remains slower due to its more complex architecture.
Overall, these complexity and latency results highlight a trade-off across hardware platforms. The 4D cascaded regression model has the lowest memory requirements and computational cost, achieving the fastest CPU execution in both single-link and batch evaluations. Among the neural models, PARN requires larger memory and computation than the regression models, yet maintains relatively fast inference on both CPU and GPU---particularly in GPU batch evaluations, where its latency is close to that of the regression models. PA-MoE has the highest memory requirements and computational cost, resulting in longer inference times on both CPU and GPU. However, spectral pre-routing helps reduce its computational load during batch evaluation.

\section{Conclusion}
\label{sec:conclusion}

In this work, we have investigated broadband THz path loss modeling for aerial networks and generated a dataset covering four atmospheric profiles, three aerial communication scenarios, and the $0.1$--$1.0$~THz frequency range. To address diverse propagation conditions across both operational bands and absorption peak regions, we have proposed three ML-based models: a compact 4D cascaded regression model, a single neural network (PARN), and a mixture-of-experts architecture (PA-MoE) combining specialized experts through regional gates. We have evaluated these models against existing regression baselines in terms of broadband accuracy, parameter count, computational complexity, and inference latency on CPU and GPU hardware.

The results show that the 4D model closely matches the accuracy of more complex regression baselines within operational bands while using the fewest parameters and achieving the fastest inference speed. Compared with per-sub-band regression baselines, both neural models avoid severe error spikes near absorption peaks and reduce NRMSE by one to over two orders of magnitude across the full $0.1$--$1.0$~THz spectrum. PARN offers a balance between broadband accuracy, compact single-model parameter storage, and fast inference, particularly in GPU batch evaluations. PA-MoE achieves the lowest prediction error under all conditions---reducing NRMSE in Dr2Dr and U2U links by over an order of magnitude within operational bands and by more than two orders of magnitude across the full spectrum---at the expense of a larger parameter count and longer inference latency. Together, these models offer distinct trade-offs across accuracy, storage, and evaluation speed to meet diverse aerial application requirements.

\bibliographystyle{IEEEtran}
\bibliography{references}

\end{document}